\documentclass[12pt,reqno]{amsart}

\usepackage[T1]{fontenc}
\usepackage[english]{babel}
\usepackage{lmodern}

\usepackage{microtype}

\usepackage{amsmath,amssymb,amsfonts,amsthm,mathtools}
\usepackage{mathrsfs}
\usepackage{graphicx}
\usepackage{enumitem}
\usepackage{xcolor}
\usepackage[colorlinks=true,linkcolor=blue,citecolor=blue,urlcolor=blue]{hyperref}
\usepackage[nameinlink,capitalize]{cleveref}
\usepackage{dsfont}

\usepackage{braket}    

\DeclareMathOperator{\sgn}{sgn}

\numberwithin{equation}{section}

\newtheorem{theorem}{Theorem}[section]

\newtheorem{proposition}[theorem]{Proposition}
\newtheorem{lemma}[theorem]{Lemma}
\newtheorem{corollary}[theorem]{Corollary}

\theoremstyle{definition}

\theoremstyle{remark}

\DeclareMathOperator{\dist}{dist}

\DeclareMathOperator{\Impart}{Im}

\renewcommand{\Im}{\operatorname{Im} }
\renewcommand{\Re}{\operatorname{Re} }

\newcommand{\N}{\mathbb N}

\newcommand{\R}{\mathbb R}
\newcommand{\C}{\mathbb C}
\newcommand{\E}{\mathbb E}

\newcommand{\G}{\mathbb{G}}
\newcommand{\T}{\mathbb{T}}
\newcommand{\1}{\mathds{1}}

\newcommand{\hGamma}{\widehat\Gamma}

\newcommand{\ssigma}{\boldsymbol{\sigma} }  
\newcommand{\stau}{\boldsymbol{\tau} }
\newcommand{\h}{\mathbf{h}}  

\newcommand{\eps}{\varepsilon}

\newcommand{\bt}{t}  

\newcommand{\abs}[1]{\left\lvert #1\right\rvert}

\newcommand{\be}{\begin{equation}}
\newcommand{\ee}{\end{equation}}
\newcommand{\ba}{\begin{align}}
\newcommand{\ea}{\end{align}}

\usepackage{tikz}
\usetikzlibrary{arrows.meta}

\definecolor{frozenblue}{RGB}{20,20,180}

\title{Spectral transition in a many-particle  
dynamical stack with a random field}

\author[M. Aizenman]{Michael Aizenman}
\address{Departments of Physics and Mathematics, Princeton University, Princeton, NJ 08544, USA}
\email{aizenman@princeton.edu}

\author[S. Warzel]{Simone Warzel}
\address{Departments of Mathematics and Physics, TU M\"unchen, 85747 Garching, Germany}
\email{simone.warzel@tum.de}

\date{\today}

\begin{document}

\begin{abstract} 
A quantum system of spin-$1/2$ particles on the line whose dynamics are driven by a $z$-oriented random field and adsorption/evaporation at a single end is shown to exhibit both a regime of complete localization, in the spectral and the dynamical sense, and a regime in which the absolutely continuous spectrum almost surely covers the entire real line. 
While the many-particle system's configuration space resembles that of a single particle on a tree graph, the localization-delocalization phenomena differ in striking ways: 
unlike the one-particle case, there is no spectral mobility edge: depending on the disorder strength, the absolutely continuous spectrum is either almost surely empty or almost surely all of $\R$. 
\end{abstract}

\maketitle


\section{Introduction}
\label{sec:introduction}
\subsection{The model}
\begin{figure}[htbp]
\centering
\includegraphics[width=0.6\textwidth]{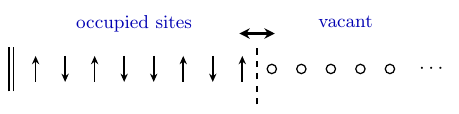}
\caption{A configuration of the stack of spin $1/2$ particles. Particles of spin $\uparrow$  or $\downarrow$  adsorb and/or evaporate at the tip.  
The system's quantum state function  in its Feynman-esque representation  evolves through superposition of histories of such steps at a steady rate, with phase shift $(-\pi/2)$ per jump,   combined with a steady  phase decrease at the  rate $\lambda U(\ssigma) $.}
\label{fig:frozen-vacant}
\end{figure}

We consider here the quantum dynamics of a varying number ($N$) of  spin $1/2$ particles stacked onto $\{1,2,\ldots,N\} \subset \N$.   The configuration changes through adsorption/evaporation at the leading edge, and only there, while the spins are subject to a random field (cf.~Figure~\ref{fig:frozen-vacant}).

\begin{figure}[htbp]
\centering
\includegraphics[width=0.9\textwidth]{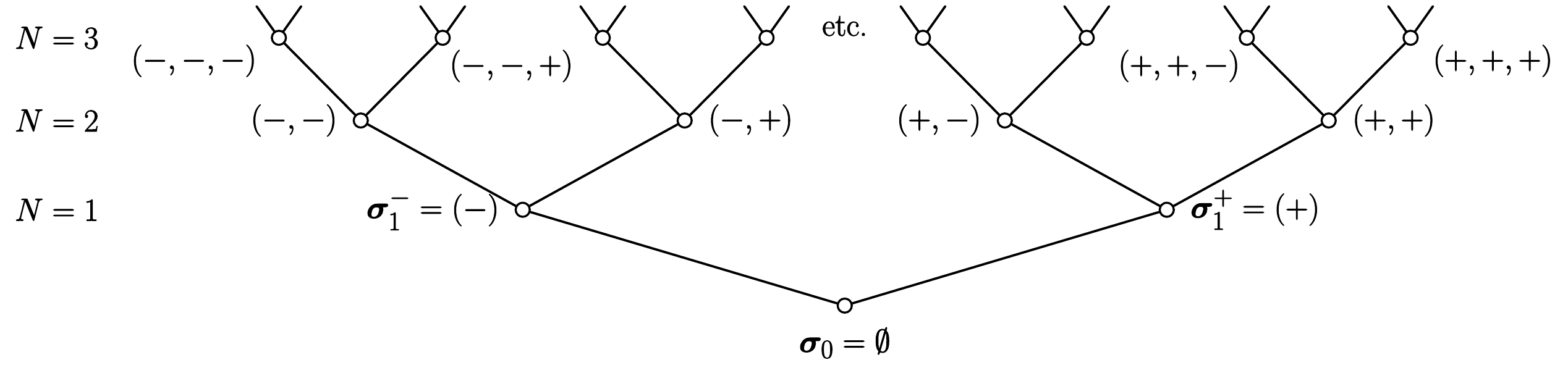}
\caption{The tree representation of the stack's configuration space}
\label{fig:binary_tree}
\end{figure}

More explicitly,  the configuration is described in terms of 
\be 
  \ssigma = (\sigma_1, \sigma_2, \ldots, \sigma_N), \qquad
    \ssigma \in \{1,-1\}^{N},
\ee
with the particle number denoted  $|\ssigma| := N$.   
Also admissible is   $N=0$,  corresponding to the empty configuration which will be denoted $\ssigma_0:=\emptyset$. 
The system's configuration space is naturally identified with the  binary tree $ \T $ rooted at $ \ssigma_0 $.  In line with the above described dynamics, two vertices $  \ssigma ,  \ssigma' $ are connected by an edge iff $   |\ssigma'|- |\ssigma|   =\pm 1 $ and $ \sigma'_j= \sigma_j  $ for all $ j < \max\{|\ssigma'|, |\ssigma | \} $ (cf.~Figure~\ref{fig:binary_tree}). 

The system's  Hamiltonian is a random operator  
of the form
\begin{equation} \label{H}
   H(\lambda, \h, U_0)
   \coloneqq T + \lambda  U \,,
\end{equation}
acting in the Hilbert space $ \ell^2(\T) $, with $T $  the adjacency operator on the tree graph and  $ U $  a random potential of the form
\begin{equation} \label{U}
 U(\ssigma) \equiv U(\ssigma;\h, U_0) \coloneqq U_0 \, + \, \sum_{j=1}^{|\ssigma|}   h_j \, \sigma_j
\end{equation}
scaled by the disorder parameter $\lambda > 0 $.  Here $\h = (h_1, h_2, \ldots)$ are the fields on the positions in the stack, and $U_0 = U(\ssigma_0)$ is an auxiliary field.  We impose the following assumption on the randomness, and subsequently tighten the notation, by lumping the random variables into  $\omega = (\h, U_0) \in \R^{\N}\times \R$.
\begin{enumerate}
\item
 The field's components  $(h_j)$ 
are given by independent and identically distributed (IID) random variables of 
 probability distribution $\rho$ on $\R$ supported in $[-1,1] $, which we assume to be absolutely continuous (ac) with a bounded and symmetric density, i.e.\ $\rho(dh) = \rho(h) dh  $ with some $ \rho \in L^\infty_c(\R) $ such that $ \rho(h) = \rho(-h) $. The  uniform probability
distribution over $[-1,1]$, i.e. $\rho(h) = \1 \big[ |h|\leq1\big]/2$ is an example. 
 \item
 The term $U_0$ has no effect on the nature of the spectrum, and the quantum dynamics, other than an energy shift. However, its inclusion increases the similarity between the conditions at the root and at other sites of $\T$.  It is also a convenient degree of freedom to have for the analysis that ensues.    
For that, we take for its distribution the standard Cauchy probability measure, $\mathbb{P}( U_0 \in du ) =  \pi^{-1} (u^2+1)^{-1} du $,   independent of $ \h $. 
\end{enumerate}

 The system presented above was introduced  in~\cite{JWAP26}, expressed in terms of semi-infinite configurations of $S=1$ spinors. Represented in the $ Z $-basis of spin-$1 $, the $j$th spin state $\sigma^z_j=0$ corresponds to a vacancy -- in the terms used here. The Hamiltonian~\eqref{H} then agrees, up to the global energy shift by $ \lambda U_0 $, with the generator of a constrained dynamics of a spin-$1 $ PXP-type spin chain restricted to  the cyclic subspace corresponding to a single wall. 
The localization-delocalization transition, on which we elaborate here, has been numerically reported in~\cite{JWAP26}, where also a slightly different proof of the exponential decay of the Green function (Theorem~\ref{G_root}) can be found. While the latter is known to imply slow propagation (cf.~\cite{JWAP26}), dynamical localization in the sense of an exponential bound on the eigenfunction correlator associated with the full spectrum needs further analysis, which we provide here.  
 
The tree structure of the system's configuration space, naturally  brings to mind the
 extensively studied Anderson localization-delocalization transition of a single particle on a tree graph~\cite{AAT, K98, ASW06, FHS07, AiWa2013, AgLo, DrSm,JLW26,JL26}.  In contrast, the number of distinct random variables which determine the Hamiltonian's restriction to $|\ssigma| \leq L$  increases only as $L$, rather than $2^{L+1}-1$ of the one particle model.  Consequently, the potential energies of different sites of $ \T $, are not independent.      
 Furthermore,  the potential energy  is not homogeneous over $\T$.  Instead,  its typical range spreads out as $O(\sqrt{L})$.

\subsection{Summary of the main results} \mbox{} 

The results presented here on the model's spectrum and dynamics include some which apply regardless of the strength of the disorder, as long as $\lambda> 0$, and others which depend on it.  A striking feature of the many-particle system is that the regimes of localization and delocalization are not separated by a spectral mobility edge for typical realizations $H(\lambda,\omega)$, as is the case for a single particle on a tree~\cite{AiWa2013, AgLo}.  Instead, the distinction is between strong or weak disorder, and the implications apply at all energies.  

\noindent \underline{\it Regardless of the strength of the disorder:}

For any of its realizations $ \omega $, the operator $H(\lambda,\omega)$ is essentially self-adjoint on its natural domain, which is the subspace of functions of compact support.   That is an elementary consequence of the observation that 
$H(\lambda,\omega)$ differs by only  the bounded kinetic term (of norm $\|T\| = 2\sqrt 2$) from the self-adjoint multiplication operator $\lambda U$.  

For the spread of the spectrum we show in Section~\ref{sec_ess}:
\begin{theorem}[Spectrum] \label{thm_1}
For any $\lambda > 0$, the spectrum of $H(\lambda,\omega)$ almost surely covers the entire real line $ \R $. 
\end{theorem}

To avoid confusion, let us recall that  the spectrum $\Sigma(H)$ of a self-adjoint operator   
is, by its definition,  a closed set (the complement of the operator's resolvent set).   Thus $\Sigma(H)=\R$ is not inconsistent with the spectrum being based on just a countable collection of proper eigenvalues -- provided they form a dense subset of $\R$.

The operator's {\it absolutely
continuous} (ac) spectrum $ \Sigma^\textrm{ac}(H) $ is defined as the spectrum of the restriction of $H$ to the absolutely continuous subspace of the Hilbert space. 
It agrees with the essential closure of the set
\be \label{eq:Sigma_ac}
 \bigcup_n \Big\{ E\in \R \, : \,
 0 < \Im \bra{\psi_n} \frac{1}{H - (E+i0)} \ket{\psi_n} < \infty \Big\} ,
\ee
with $\{\psi_n\}$ an orthonormal basis of the Hilbert space in terms of the limit  $ \lim_{\eta \downarrow 0} \bra{\psi_n} \frac{1}{H - (E+i\eta)} \ket{\psi_n}  $, which exists at Lebesgue almost every $ E \in \R $. (Here and in the following, we employ Dirac's bra-ket notation.) The set in \eqref{eq:Sigma_ac} can change between different bases, but only over energy sets of measure zero (subsequently denoted by mod $0$).

The following dichotomy contrasts with energy-dependent transitions in one-particle models.  

\begin{theorem}[AC null-full dichotomy] \label{thm_2}  For any $\lambda > 0$,  
the absolutely continuous spectrum of $H(\lambda,\omega)$ is either almost surely empty, or is almost surely all of $\R$. 
\end{theorem}

The same holds true for the support of the ac component of the spectral decomposition of the vector $\ket{\ssigma_0}\in \ell^2(\T)$. (The point is explained in the remark following Corollary~\ref{cor_recursion}.) 

This result  may be seen as resonating with the suggested absence of mobility edge transition  in many particle systems (as function of energy or temperature), the possibility of which was raised in~\cite{DRHMS16}.\\

\noindent \underline{\it Features dependent on the disorder's strength}
\nopagebreak

The following result improves the localization statement at large-disorder of~\cite{JWAP26}.
\begin{theorem}[Localization at large disorder]  \label{thm_3}
For sufficiently large $\lambda$, the operator $H(\lambda,\omega)$ almost surely is of  pure-point spectral type (i.e. has a complete orthonormal set of square-integrable eigenvectors), and exhibits complete exponential dynamical localization in the sense that there is some $ \delta > 0 $ such that for all $\ssigma\in \T$:
\be
\sum_{\stau \in \T } 2^{\delta (|\stau|- |\ssigma|) } \ \E \left[ \sup_{t\in \R} \left| \bra{\ssigma } e^{-itH } \ket{\stau} \right|^2 \right] < \infty . 
\ee
\end{theorem}

The proof, which is found in Section~\ref{sec:proofdynloc}, proceeds through an exponentially decaying bound on the {\it eigenfunction correlator}, established through the Green function's fractional moment bounds. 
In this, the analysis presented here follows an approach that was developed in mathematical studies of the Anderson localization in one-particle Hamiltonians  (cf. \cite{AM93, Ai94, ASFH01} and references therein).   
However, in the  multi-particle case the proofs are more involved due to the presence of strong correlations in the potential energies of distant configurations, and the absence of purely local de-correlating noise~\cite{AiWa09,ChSu14}.

For weak-disorder we prove: 

\begin{theorem}[Delocalization]  \label{thm_4} 
For $\lambda > 0 $ small enough the absolutely continuous spectrum of $H(\lambda,\omega)$ almost surely covers $\R$, in the sense that $\Sigma^{\textrm{ac}}(H(\lambda,\omega) )= \R$ for almost all $ \omega$.  
\end{theorem} 

The proof, which is the topic of Section~\ref{sec:Im}, adapts and extends to the multi-particle  context our earlier fluctuation-based  analysis of the stability under weak disorder of the ac spectrum on tree graphs \cite{ASW06}. 
However the many-body system is driven by far fewer independent degrees of freedom.  Consequently, the corresponding steps are established by different arguments.  And unlike  the one particle case~\cite{K98, AiWa2013}, when ac spectrum shows up, it extends to all $\R$ -- as described in Theorem~\ref{thm_2}.

\section{Spectral range}\label{sec_ess}

Throughout our discussion, we shall be switching back and forth between the operator $H(\lambda,\h,U_0)$ and its reduced version
 $\widehat H(\lambda,\h) \coloneqq H(\lambda,\h,0)$.  The two are related by the simple energy shift: 
\begin{equation} \label{U0_shift}
   H(\lambda, \h, U_0) = \widehat H(\lambda, \h) + \lambda U_0 \1 \, .
\end{equation}

The operator's essential spectrum $\Sigma^\textrm{ess}(\widehat H) $ (defined through the Weyl criterion)  is a convenient starting point. 
(Here and in the  discussion which follows, we feel free to omit variables when their value may be  understood from the context.)

\begin{lemma}[Essential spectrum]\label{lem:ess}
For every realization of the random field $\h$, the essential spectrum of $\widehat H(\lambda,\h) $ meets the interval $[-2M,2M]$, where $M=\sqrt{\lambda^2+3}$.
\end{lemma}

\begin{proof}  At a given $\h\in [-1,1]^\N$, consider the sequence of configurations obtained by iteratively 
choosing the signs $\sigma_j$, each against the previous partial sum: $\sigma_j=-\sgn\big(h_j\sum_{i<j}h_i \sigma_i\big)$, with $\sgn0:=1$. Under this algorithm the partial sums stay in $[-1,1]$, and one obtains an infinite sequence of configurations  $\ssigma^{(n)}$, one at each depth $n$, with $\lambda |U(\ssigma^{(n)})|\le\lambda$.
Hence, the system admits an infinite set of orthonormal functions, $\ket{\ssigma^{(n)}}\in \ell^2(\T)$, for which 
\be  \|\widehat H\ket{\ssigma^{(n)}}\|^2= [\lambda\, U(\ssigma^{(n)})]^2+\deg \ssigma^{(n)}\le \lambda^2+3\;  (= M^2)\,. 
\ee 
 Let $P$ be the spectral projection of $\widehat H$ onto $[-2M,2M]$. Since $\widehat H$ has norm larger than $2M$ on the range of $1-P$, we conclude $\|(1-P)\ket{\ssigma^{(n)}}\|\le\frac12$.  Therefore  $\|P\ket{\ssigma^{(n)}}\|^2\ge\frac34$ for every $n$. The fact that this does not tend to zero implies that $P$ is of infinite rank.  It follows that $[-2M,2M]$ contains a point of the essential spectrum.
\end{proof}

To say more we next turn to considerations of the operator's approximate eigenfunctions.

\subsection{Local approximate eigenfunctions}

\begin{lemma}
\label{lem:soft}
For every $\varepsilon>0$ there exist an energy $E_{\lambda,\h}\in[-2M,2M]$ and a function $\psi_{\lambda,\h,\eps}\neq0$, supported on finitely many sites and vanishing at the root ($\ssigma_0$) such that
\be
\|(\widehat H(\lambda,\h)-E_{\lambda, \h})\psi_{\lambda,\h,\eps}\|\le\varepsilon\,\|\psi_{\lambda,\h,\eps}\| .
\ee
\end{lemma}
\begin{proof} The proof makes use of Lemma~\ref{lem:ess}. 
To select the energy $E_{\lambda,\h}$ in a measurable manner, let 
\be E_{\lambda,\h}=\inf \left\{\Sigma^{\textrm{ess}}\big(\widehat H(\lambda,\h)\big) \cap [-2M,2M] \right \}\,, \ee 
which is well defined since the intersection is non-empty by Lemma~\ref{lem:ess} and the essential spectrum is a closed subset of $\R$. 

The states whose energy lies within $\varepsilon/2$ of $E=E_{\lambda,\h}$ 
form an infinite-dimensional space. Every such state $\phi$ satisfies $\|(\widehat H-E)\phi\|\le\frac\varepsilon2\|\phi\|$. Imposing the single linear condition $\phi(\ssigma_0)=0$ still leaves plenty of approximate eigenstates $\phi$.

It remains to make the support finite. Since $T$ is bounded and $U$ acts by multiplication, finitely supported functions form a core for $\widehat H$. Hence there are finitely supported $f_N$ with $f_N\to\phi$ and $\widehat Hf_N\to\widehat H\phi$ in $\ell^2(\T) $. In particular $f_N(\ssigma_0)\to\phi(\ssigma_0)=0$.  Thus the function $\ket{\psi_N}:=\ket{f_N}-f_N(\ssigma_0)\ket{\ssigma_0}$ vanishes at the root and has the same limits. For $N$ large, 
$\psi_N$ satisfies $\|(\widehat H-E)\psi_N\|\le\varepsilon\|\psi_N\|$, which completes the desired conditions.  The specific choice of the state as a measurable function of $(\lambda,\h,\eps)$   may be done through a series of optimization conditions, whose details we skip here.  
\end{proof}

\noindent {\bf Remark:} The vanishing of $\psi_{\lambda, \h,\varepsilon}$  at the root is a key feature of the above construction.  It implies that 
each  of these functions continues to serve as a local approximate eigenfunction also for arbitrary extensions of  $H(\lambda, \h,U_0)$ into the $\ell^2 $ space of any larger graph  obtained through an extension of $\T$ through its root.

\subsection{The operator's spectrum is all of $\R$}
Subsequently, we 
deal with restriction of the operator to the $ \ell^2$-space of a subset $B \subset \T$, which will be denoted $ H_B(\lambda, \h, U_0) $. Its action on $\ell^2(B)$ agrees with
\begin{equation} \label{H_B}
   H_B(\lambda, \h, U_0) \coloneqq P_B \, H(\lambda, \h, U_0) \, P_B
\end{equation}
where $P_B$ is the orthogonal projection onto $\ell^2(B)$.  
For $B = \T$ the subscript in $H_B(\lambda,\h,U_0)$ is omitted, as will also 
be some of its other parameters -- when their values are deemed clear from the context.
Similarly $\widehat H_B(\lambda,\h) \coloneqq H_B(\lambda,\h,0)$.
\begin{proof}[Proof of Theorem \ref{thm_1}]
The theorem's assertion, that  $\Sigma(H(\lambda, \h, U_0)) = \R$ almost surely,  is 
equivalent to the statement that given any finite interval $I\subset \R$ and $\varepsilon >0$ there exists a collection of non-zero functions $\{{\Psi_\alpha\}}$ and energies $\{E_\alpha\}$  such that for all $ \alpha $:
\be \label{dense_AEV}
\|[H(\lambda, \h, U_0) - E_\alpha]  {\Psi_\alpha} \| \leq \varepsilon  \|  {\Psi_\alpha}\|  \,, \quad \mbox{and} \quad \bigcup_\alpha \ 
[E_\alpha -\varepsilon, E_\alpha +\varepsilon] \supset  I \,. 
\ee  

To prove the almost-sure existence of such an $\eps$-dense cover for the arbitrarily specified  finite interval $I$, 
we consider the collection of  $2^L$ forward subtrees $\T_{\ssigma}$ rooted at the sites in the set
$
\left\{ \ssigma\in \T \, :\, |\ssigma|=L \right\} \,.
$  
For each such $\ssigma $ and each realization of  $\h$,  the restriction $H_{\T_{\ssigma}}(\lambda,\h,U_0)$ shares the same field, which is the shift $S^L\h := ( h_{L+1},h_{L+2}, \dots ) $, but differs in the additive energy term $\lambda\, U(\ssigma)$.  
Thus, the construction of Lemma~\ref{lem:soft}, as explained in the above remark, implies the existence of a  collection of $\varepsilon$-approximate eigenvalues at all energies in the set 
\be \label{E_L}
\mathcal E_{L;\lambda, \h} := \{\lambda \, U(\ssigma) + E_{\lambda, S^L\h}\, :\, |\ssigma| = L\}\,.
\ee  

It remains to prove that for each finite interval $I$ with probability one there exists  $L<\infty$ for which the set $\mathcal E_{L;\lambda, \h}$  is $ \eps$-dense in $I$. 

The similar statement that $\mathcal E_{L;\lambda, \h}$  is $\lambda$-dense in $I$ 
is true by  
the greedy algorithm which was used in the proof of Lemma~\ref{lem:ess} combined with the 
observation that, by the Law of Large Numbers,  $\lim_{L\to \infty} \sum_{j=1}^L   |h_j|=\infty$ for almost all $\h$.  

A refined approximation scheme is obtained by 
setting aside $k<\infty $ 
 distinct pairs $(2j_n-1, 2j_n)$ satisfying for all $ n \in \{1, \dots, k\}$
\be \label{h_conditons}
 |h_{2j_n-1}-h_{2j_n}|< \eps\,, \quad \mbox{ and} \quad  
\sum_{n=1}^k |h_{2j_n-1}-h_{2j_n}| >1 \, .
\ee
For these pairs, we restrict the spins to opposite values,
$\sigma_{2j_n-1}=-\sigma_{2j_n}$.
Under the greedy algorithm subject to this constraint,
each selected pair changes the accumulated sum by
$\pm|h_{2j_n-1}-h_{2j_n}|$, hence by less than
$\varepsilon$ in absolute value. 

For the convenience of presentation the revised algorithm  is described more explicitly in Proposition~\ref{prop_greedy} below. When applicable, it allows us to conclude that the collection
of values $\{U(\sigma):|\sigma|=L\}$ is $\varepsilon$-dense
in an interval which, with the selected pairs held fixed,
expands linearly in both directions as $L\to\infty$. 
  However, to apply it,  one first needs to establish the almost-sure existence of a finite set of distinct pairs  satisfying \eqref{h_conditons}. 

For any non-atomic probability distribution $\rho$,
the symmetrization lemma gives, for every $\varepsilon>0$,
\begin{equation}
  \mathbb P_{\rho\otimes\rho}
  \bigl(0<|h_1-h_2|<\varepsilon\bigr)>0.
\end{equation}
By the law of large numbers, it then readily follows that for almost every $\h$, there is $L$ large enough for which the first $L$ values $(h_1, \dots, h_L)$ include a finite collection of pairs  satisfying~\eqref{h_conditons}.  

To obtain~\eqref{dense_AEV}, we choose pairs satisfying~\eqref{h_conditons} with $\varepsilon/\lambda$
in place of $\varepsilon$, and hold this finite collection
fixed as $L$ increases.
Proposition~\ref{prop_greedy} is then applicable with $A_L$ 
growing linearly almost surely. It hence gives
$\varepsilon/\lambda$-density of the unscaled potential
values, and hence $\varepsilon$-density of the approximate
energies $\mathcal E_{L;\lambda,\mathbf h}$ on the
corresponding translated and rescaled intervals. Since $E_{\lambda,S^L\mathbf h}\in[-2M,2M]$, these intervals
eventually contain any prescribed bounded interval $I$. 
Using the approximate eigenfunctions from Lemma~\ref{lem:soft} one arrives at \eqref{dense_AEV} completing the proof of Theorem~\ref{thm_1}.  
\end{proof} 

\begin{proposition} \label{prop_greedy}
Let $\{h_j\}_{j=1}^L$ be a finite bounded sequence within $[-1,1]$   
which includes a collection of distinct pairs of consecutive terms 
 $\{(h_{2j_n-1}, h_{2j_n})\}_{n=1}^k$   satisfying \eqref{h_conditons}, with $1\le j_n\le \lfloor L/2\rfloor$.
Then   the set 
\be  
\mathcal U_{L,\h} := \left\{\sum_{j=1}^L h_j \, \sigma_j \,  :\, \sigma\in \{-1,1\}^{L} \right\}
\ee 
is $\eps$-dense in the interval $[-A_L,A_L]$, for 
\[
A_L:=\sum_{\substack{1\le j\le L\\j\notin\tau}}|h_j|, \quad\mbox{with}\quad  \tau:=\bigcup_{n=1}^{k}\{2j_n-1,2j_n\}.
\]
\end{proposition}

\begin{proof}
We need to show that under the stated assumptions for any $X\in [-A_L,A_L]$   there exists $(\sigma_j)_{j=1}^L$ for which 
\be\label{greedy_eps}
|X- \sum_{j=1}^L h_j \, \sigma_j | \leq \eps\,.
\ee
The following two-part construction establishes that. In both  we apply the greedy algorithm that was employed in the proof of Lemma~\ref{lem:ess}.  

First, $\sigma_j$ are defined successively for $1\leq j\leq L$,  skipping over the indices in $ \tau$. At each step, $\sigma_j$ is selected so that the increment $h_j\sigma_j$ pulls the sum towards $X$, potentially overshooting it.  For  $|X|\leq A_L$  the sum is guaranteed to reach within distance $1$ of $X$, and not overshoot it by more than $1$.  At the termination of this part of the construction 
\be \label{greedy_1}
\left| X- \sum_{j=1}^L h_j \, \sigma_j \, \1[j \not\in \tau] \right|  \leq 1\, .
\ee 

Next, $\sigma_j$ are selected successively for the paired indices, at each step restricted by the condition $\sigma_{2j_n-1}=- \sigma_{2j_n} $.  The pair then contributes either sign of $ |h_{2j_n-1}-h_{2j_n}| $. As before,  the choice is made so that the corresponding partial sum's increment is oriented towards $X$. 
By~\eqref{h_conditons},
every step has size less than $\varepsilon$, while their
total length exceeds $1$. It hence exceeds the initial residual
error. The same greedy argument therefore gives \eqref{greedy_eps} at the termination of the second part.  
\end{proof}

\noindent\textbf{Remark:}  A key role in the argument is played by the existence of
\emph{soft modes}, in the form of spin flips which allow one
to fine-tune the approximate eigenvalue's energy.
Under the non-atomicity assumption, simultaneous pair flips
are not needed if $0\in\operatorname{supp}\rho$. 
Single-site flips can then use arbitrarily small nonzero
fields. The use of paired flips yields the desired
conclusion for every non-atomic probability distribution
$\rho$ supported in $[-1,1]$, without requiring
$0\in\operatorname{supp}\rho$.
The simple pairing used above suffices for its purpose. 
It can, however, be improved to yield better approximations 
of the spectrum at finite $L$.

\section{Spectral dichotomy}

  \subsection{Recursion relation for stable spectral components}\mbox{} \label{sec_recursion}

As already demonstrated in the previous section,  much of the simplification of the analysis on trees draws from the fact that upon the removal of the root (or of any finite connected set that includes it) the infinite graph decomposes into a union of a number of similar graphs.  This results in exact non-linear self-consistency relations.  

For their presentation, we denote by $\ssigma_1^+$ and $\ssigma_1^-$ the two descendants of the root, i.e. the one-particle configurations $(+1)$ and $(-1)$.
We focus on the reduced operator $\widehat H(\lambda,\h)$, related to $H$ by~\eqref{U0_shift}. 
The deletion of a finite number of hopping terms in the Hamiltonian is a finite rank perturbation.  While it may affect the operator's singular spectra (cf.~\cite{Sim95}), it does not affect the operator's essential spectrum $\Sigma^{\text{ess}}(H)$.  It also does not affect 
$\Sigma^{\text{ac}}(H)$.  These  observations yield the following recursion relation.

 \begin{proposition}[A recursion relation for $\Sigma^{\text{ess}}$ and $\Sigma^{\text{ac}}$] \label{prop_replica}
For every $\h$ and $ \lambda$, the essential spectrum and the ac spectrum of $\widehat H(\lambda,\h)$ coincide with 
the corresponding spectra of the direct sum of operators
\be \label{replicate_1}
\Big[\widehat H(\lambda, S\h) + \lambda h_1 \1 \Big] \; \oplus \; \Big[\widehat H(\lambda, S\h) - \lambda h_1 \1\Big]
\ee
acting in $\ell^2(\T_{\ssigma_1^+}) \oplus \ell^2(\T_{\ssigma_1^-})$. 

More generally, for any $N<\infty$:
\be
\Sigma^{\text{ess}}(\widehat H(\lambda,\h)) = \Sigma^{\text{ess}}(H_\oplus^{(N)}(\lambda,\h) )  
\quad \mbox{and} \quad \Sigma^{\text{ac}}(\widehat H(\lambda,\h)) = \Sigma^{\text{ac}}(H_\oplus^{(N)}(\lambda,\h) )
\ee
where
\be \label{replicate}
H_\oplus^{(N)}(\lambda,\h)  \, := \, \bigoplus_{\ssigma: \, |\ssigma| =N}  \Big[\widehat H(\lambda, S^N\h) + \lambda U(\ssigma) \1 \Big] , \qquad
U(\ssigma) = \sum_{j=1}^N h_j \sigma_j \, .
\ee
The direct sum runs here over the $2^N$ configurations $\ssigma \in \{-1,1\}^N $ of length $N$, and the corresponding operators act   in $\bigoplus_{\ssigma: \, |\ssigma| =N} \ell^2(\T_{\ssigma})$.
 \end{proposition}
 
To assist reading these relations we note that the shifts $\pm\lambda h_1$ in \eqref{replicate_1} reflect the fact that the subtree $\T_{\ssigma_1^\pm}$ forward of $\ssigma_1^\pm$ is a copy of $\T$, on which the potential is that of $H(\lambda, S\h, \pm h_1)$, i.e. of the operator with the shifted field sequence $S\h = (h_2, h_3, \ldots)$ and root field $\pm h_1$.  By \eqref{U0_shift}, $H(\lambda, S\h, \pm h_1) = \widehat H(\lambda, S\h) \pm \lambda h_1$.
Likewise, in \eqref{replicate} the configurations $\ssigma$ serve as indices of the $2^N$ replicas of $\ell^2(\T)$, the replica indexed by $\ssigma$ carrying $H(\lambda, S^N\h, U(\ssigma)) = \widehat H(\lambda, S^N\h) + \lambda U(\ssigma) \1 $.  

 \begin{proof}[Proof of Proposition~\ref{prop_replica}] For $N=1$, consider the removal of the two hopping terms between the root and its descendants $\ssigma_1^\pm$, which is a self-adjoint perturbation of rank at most four.  The thus depleted operator is the direct sum of the multiplication by $\lambda U(\ssigma_0) = 0$ on the one-dimensional space spanned by $\ket{\ssigma_0}$, and of the restrictions of $\widehat H(\lambda,\h)$ to $\ell^2(\T_{\ssigma_1^\pm})$, which, as explained above, are unitarily equivalent to the two summands in \eqref{replicate_1}.  The one-dimensional summand contributes neither to the essential nor to the absolutely continuous spectrum.  The claim hence follows from the stability of the essential spectrum under compact perturbations (Weyl's theorem), and of the absolutely continuous component, up to unitary equivalence, under trace-class perturbations (Kato--Rosenblum theorem).

The case of general $N$ follows by similar argument, in which the finite rank perturbation is the removal of the finite number of the Hamiltonian's hopping terms involving configurations of length shorter than $N$.   
\end{proof} 

\begin{corollary} \label{cor_recursion}
For every $\h$ and $ \lambda$, 
\be \label{self_consist_1}
\Sigma^{\textrm{ac}}\big(\widehat H(\lambda,\h)\big) \, = \,
\Big[ \Sigma^{\textrm{ac}}\big(\widehat H(\lambda, S\h)\big) + \lambda h_1 \Big]
\, \cup \,
\Big[ \Sigma^{\textrm{ac}}\big(\widehat H(\lambda, S\h)\big) - \lambda h_1 \Big] ,
\ee
where $W + a := \{E + a \, : \, E \in W\}$.  More generally, for every $N<\infty$:
\be \label{self_consist}
\Sigma^{\textrm{ac}}\big(\widehat H(\lambda,\h)\big)
\, = \, \bigcup_{\ssigma: \, |\ssigma| =N}
\Big[ \Sigma^{\textrm{ac}}\big(\widehat H(\lambda, S^N\h)\big) + \lambda U(\ssigma) \Big] \, .
\ee
The same holds true for the essential spectrum $\Sigma^{\textrm{ess}}\big(\widehat H(\lambda,\h)\big)$.
\end{corollary}


\begin{proof}
The {\it ac} or {\it essential} spectrum of the finite direct sum in \eqref{replicate} is the union of the {\it ac} or {\it essential} spectra of the summands, and for each of those, the {\it ac} spectrum of $\widehat H(\lambda, S^N\h) + \lambda U(\ssigma) \1$ is that of $\widehat H(\lambda, S^N\h)$ translated by $\lambda U(\ssigma)$. 
\end{proof}

\noindent{\bf Remark:} Direct analogs of \eqref{self_consist} also hold true for the {\it ac} component of the spectral decompositions of the single site vectors $\ket{\ssigma}\in \ell^2(\T)$ under the restrictions of $H$ to the corresponding forward subtrees of $\T$.

\subsection{A relevant general principle} 

To extract information from the self-consistency  relation~\eqref{self_consist_1} 
one may either consider its implications under repeated iterations, as in \eqref{self_consist}, or alternatively 
use the following 
general  principle.

\begin{proposition} \label{prop_recursion}  
Let $(\Omega,\mathcal F,\mathbb P)$ be a probability space on which $S$ is a measure preserving
 ergodic mapping, and  
\be \label{assumption}
    \omega\longmapsto W_\omega\subset\R
\ee
a random measurable subset of $\R$, to be understood as defined mod $0$ (i.e.\ modulo Lebesgue-null sets).  
Assume that
\begin{equation} 
   W_\omega =    \bigl(W_{S\omega}+h\bigr)   \cup   \bigl(W_{S\omega}-h\bigr) \qquad  \mbox{$\pmod 0$} 
   \label{sshift} 
\end{equation}
where $h = h(\omega)$ is a random variable which is independent of  $W_{S\omega}$, of a symmetric and absolutely continuous distribution $\rho(dh)$
 with $\E_\rho (|h|)<\infty$. Then 
\be
  \begin{aligned}
      \mbox{either} \qquad & W_\omega=\mathbb R\pmod 0  \quad \mbox{almost surely}\\
      \mbox{or}\qquad  & |W_\omega|=0 \quad \mbox{almost surely},
  \end{aligned}  
\ee
where $|W|$ denotes the set's Lebesgue measure.
\end{proposition}

The proof is given in Appendix~\ref{App_dichotomy}.  

\subsection{Proof of the absolutely continuous spectrum's dichotomy} \label{sec_ac}

\begin{proof}[Proof of Theorem~\ref{thm_2}]
By the recursion/self-consistency relation \eqref{self_consist_1}, the random set $W_\h= \Sigma^{\textrm{ac}}(\widehat H(\lambda, \h))$ meets the above proposition's conditions.  Hence for each $\lambda$ the {\it ac} spectrum of $\widehat H(\lambda, \h)$ is either almost surely empty or with probability one,  it equals $\R$ (mod. $0$).
As the full operator differs from $\widehat H$ only by a shift, $ H(\lambda, \h, U_0)=\widehat H(\lambda, \h) +\lambda U_0\1$,  this implication extends  to  
$ H(\lambda, \h, U_0)$.  
\end{proof}
\noindent{\bf Remark:} Through the above line of arguments, Proposition~\ref{prop_recursion}  also yields the following:
\begin{enumerate}
    \item an alternative proof of Theorem~\ref{thm_1} by showing that $ \Sigma^{\textrm{ess}}(\widehat H(\lambda, \h))= \R $ almost surely for any $ \lambda > 0 $. More precisely,  Lemma~\ref{lem:ess} guarantees that the essential spectrum is non-empty. Its open $1/n $ neighborhood $ W^{(n)}_{\lambda,\h} := \{ E \ : \ \dist(E, \Sigma^{\textrm{ess}}(\widehat H(\lambda, \h)) ) < n^{-1} \} $ then has positive Lebesgue measure for any $ n \in \N $. These neighborhoods inherit the recursion relation for the essential spectrum. Proposition~\ref{prop_recursion} therefore implies that $W_{\lambda,\mathbf h}^{(n)}=\mathbb R $ modulo Lebesgue-null sets almost surely for each $ n $. Taking the countable intersection, we conclude that
\[
\Sigma^{\mathrm{ess}}(\widehat H(\lambda,\mathbf h))
=\bigcap_{n\ge1}W_{\lambda,\mathbf h}^{(n)}
\]
is almost surely conull. Since the essential spectrum is closed, it must therefore equal $\mathbb R $ almost surely. 
\item the null-full dichotomy for $ W_{\lambda,\h} = \{ E \ : \ \Im \bra{\ssigma_0} (\widehat H(\lambda,\h) - E - i0)^{-1} \ket{\ssigma_0} \in (0,\infty) \} $. More precisely, taking the imaginary part of the recursion relation \eqref{hGamma_recursion}, one easily sees that $  W_{\lambda,\h} =    (W_{\lambda, S\h}+ \lambda h_1)   \cup   (W_{\lambda, S\h}-\lambda h_1) \pmod 0$. 
\end{enumerate}

\section{The Green function's  exponential decay} 

\subsection{The Green function's recursive 
factorization} 
\label{sec:green-functions}

In our analysis of the quantum state's dynamics,
 we focus on the corresponding Green function
\be
    G(\ssigma',\ssigma; z, \omega) := \bra{\ssigma'} (H(\lambda,\omega)-z)^{-1}\ket{\ssigma}
  \label{eq:green-function}
\ee
which facilitates the deployment of probabilistic tools. 
For self-adjoint operators such as  $ H(\lambda,\omega) $, it is 
defined initially for $z$ ranging over  the complex upper half-plane $\C^+$. 

For any operator of the form $H=T + \lambda U$ with $T$ the adjacency matrix on a tree graph, and $U$ a potential term, the corresponding Green function conveniently factorizes into a product of diagonal terms.  In case one of the points is the root $\ssigma_0 $, this factorization takes the form: 
\begin{equation}\label{eq:factorization}
 G(\ssigma,\ssigma_0; z, \omega) 
  = (-1)^{|\ssigma|} \prod_{j=0}^{|\ssigma|}  \Gamma\bigl(\ssigma^{(j)} ; z,\omega\bigr)\,,
\end{equation}
where $( \ssigma^{(j)} )$ is the sequence of configurations along the unique non-repeating path from the root $\ssigma_0$ to $\ssigma$, 
and 
\begin{align}
  \Gamma\bigl(\ssigma;z,\omega\bigr)
  :=\bra{\ssigma}(H_{\T_{\ssigma} }(\lambda,\omega)- z)^{-1}\ket{\ssigma} .
\end{align}
with
  $H_{\T_{\ssigma} }(\lambda,\omega)$ denoting, as in \eqref{H_B}, the restriction of $H(\lambda,\omega)$ to the subspace $ \ell^2( \T_{\ssigma})$ corresponding to the subtree forward to $ \ssigma $.

Without repeating  the proof (cf. \cite{AiWa_book} and references therein), let us note that \eqref{eq:factorization}  is the tree version of Feenberg's loop-erased path expansion   
(cf. \cite{Fe48, A58}).  
The factorization \eqref{eq:factorization} facilitates upper and lower bounds  on the Green function's fractional moments through the relation   
\begin{equation}\label{eq:goal}
  \E\Big( \abs{G\bigl(\ssigma_0,\ssigma;z\bigr)}^s \Big)
  =\E\Big(\prod_{j=0}^{|\ssigma|}
  \abs{\Gamma\bigl(\ssigma^{(j)};z\bigr)}^s\Big)\, ,
\end{equation}
with $s\in (0,1)$. (For $s=1$ the moment  
diverges as $\Im z\downarrow0$ even for a single site.)

Taking a cue from the one-particle theory on tree graphs, we shall use \eqref{eq:goal} to derive exponentially decaying bounds on the Green function's fractional moments, and through them prove localization at high enough disorder.   The key technical ideas are present in the proof of the following.

\begin{theorem}\label{G_root} 
For any $  \ssigma \in \{ -1 , 1 \}^n $, with $ n \geq 0 $, and any $ s \in (0,1) $: 
\begin{equation}\label{eq:decayGreen}
   \E\left[ \left| G(\ssigma_0 , \ssigma ; z) \right|^s   \right] \leq \left( \frac{K_s}{\lambda^s} \right)^{|\ssigma|+1}  . 
\end{equation}
The estimate is valid also for the Green function on any finite subtree of $\T$  which includes the branch $(\ssigma_0, \ssigma)$.
\end{theorem}
 
The proof combines two steps: a fractional moment bound on  a single $\Gamma$-factor, which covers the resolvent's diagonal terms, followed by the bound's telescopic boost to cover the Green function's off-diagonal terms.  
In the process we need to contend with the absence in the many-particle system of purely local disorder,   that is  independent from the rest.

\subsection{A fractional moment bound for Herglotz-Pick functions} 

In our discussion, we shall apply the following general properties of    
functions that are representable as
\begin{equation}\label{eq:Stielt}
 G(z) =  \int (x-z)^{-1} \nu(dx)  , \quad \Impart z > 0
\end{equation}
with a non-negative measure $ \nu $ on $\R$, of finite mass.  The mass can be recovered from $G$ through
\begin{equation}\label{M_simple}
\nu(\mathbb{R}) = \lim_{v\to +\infty} v\Impart G(i v) \, , 
\end{equation}
where the limit exists by monotonicity.
%
\begin{proposition}[Prop. 8.2 \cite{AiWa_book}] 
\label{lem:averaging2} 
Let $G(z)$   be a function of the form \eqref{eq:Stielt}.  Then for any $\eta>0$ and  $t>0$ the Lebesgue measure of the level-supersets of $G$ satisfies
\begin{equation}\label{Boole_like}
 \Big| \big\{v\in \R \, :\, |G(\lambda v + i\eta)| \geq t \big\}\Big |  \leq \frac{4  \nu(\R)}{\lambda t} \,. 
\end{equation}
Consequently, for any absolutely continuous probability distribution of density $\rho \in L^\infty(\R) $,  
 and $ \lambda >  0 $,  $ s \in (0,1)$:
\begin{equation} \label{frac_bound}
  \int_{\R}| G(\lambda v + i\eta ) |^s \, \rho(v)  d v \leq  \frac{1}{\lambda^s} \frac{(4 \|\rho\|_\infty \nu(\mathbb{R}))^s}{1-s}.
\end{equation}
\end{proposition}

To put  \eqref{Boole_like} in perspective, let us add that in case the measure $\nu(dx)$ is purely singular, 
the level sets of $G(\lambda v + i0) := \lim_{\eta \downarrow 0} G(\lambda v + i\eta)$ 
satisfy the {\it equality}
\begin{equation}\label{lim_eta}
 \Big| \big\{v\in \R \, :\, |G(\lambda v + i 0)| \geq t \big\}\Big |  = \frac{2\nu(\R)}{\lambda t} \,. 
\end{equation}
I.e., for $\nu(\R)=1$ the Lebesgue measure of the indicated sets
coincides with that of the corresponding sets for the function $1/x$. This remarkable identity was discovered by G. Boole~\cite{Boole} in finite dimensional context, where it is provable through polynomial relations. Its extension to Herglotz-Pick functions is presented in \cite{AiWa_Cauchy15}. 

We also recall that the general theory of Herglotz-Pick functions ensures the convergence and finiteness of the limit defining $G(E+i0)$ at Lebesgue almost all $ E $.  In case $\nu$ is purely singular, the limit is real at Lebesgue-almost every energy.  More generally, 
$\Im G(E+i0)/\pi$ is the density of the ac component of $\nu$.

The fractional moment bound \eqref{frac_bound} readily follows from the level set inequality \eqref{Boole_like}.  To see that one may split 
the integral giving the fractional moment's layer-cake representation 
into $[0,\tau] $ and $ (\tau , \infty) $, and apply  the following bound for the second part,
\be
\int_\tau^\infty
   \mathbb{P}_\rho\bigl( |G(\lambda v+i\eta) | > t \bigr)d( t^s)  \leq  \|\rho\|_\infty \int_\tau^\infty \frac{4 \nu(\mathbb{R})}{\lambda\, t} d( t^s)  =  
   \frac{s}{1-s} \,\,  \frac{M}{\tau^{1-s}} \, ,  
\ee
with $M =   4\|\rho\|_\infty \nu(\mathbb{R}) /\lambda$,  
and the probability refers to $v$ distributed with density $\rho$.
Bounding the first part by $ \tau^s $, and choosing $ \tau =  M $, yields the bound $M^s \big(1 + \frac{s}{1-s}\big) = \frac{M^s}{1-s}$, which is \eqref{frac_bound}.

The fractional moment bound \eqref{frac_bound}, serves as the first of the two steps listed above. Following is the second.

\subsection{A telescopic estimate}

For an extension of the  fractional moment bound to the two-point Green function  $ G(\ssigma,\ssigma_0; z, \omega)$ in its product representation \eqref{eq:goal}, we shall consider conditional distributions, conditioned on conveniently selected partial information.  
Due to the flip-symmetry of the  probability distribution of the $ h $-variables, 
the distribution  
of $ G(\ssigma,\ssigma_0; z, \omega)$ is the same for all $\ssigma$ of common length $|\ssigma|$.  
Thus,   we may restrict attention 
 to the $+$branch,  which rises from $\ssigma_0 $ along  configurations    
\[
\stau^{(n)}=(\underbrace{+,\ldots,+}_{n\text{ entries}}), \qquad \Gamma(n;z,\omega) \coloneqq \Gamma(\stau^{(n)} ; z , \omega)  
\]  
with the convention $ \stau^{(0)}=\ssigma_0 $. 
With that in mind, for any configuration $\stau \in \T  $ with $ |\stau |\geq 1 $, we define the $ \sigma $-algebra of measurable subsets of $\Omega$ generated by the collection of random variables
\begin{equation}\label{eq:conditioning-algebra}
 \mathcal B_{\stau}
 :=\sigma\bigl((h_j)_{j\ne |\stau|},U(\stau)\bigr).
\end{equation}
Note that by sign symmetry, the
conditional estimates for $  \mathcal B_{\stau} $ reduce to those for $  \mathcal B_k :=\mathcal B_{\stau^{(k)}}$ if $ |\stau|=k $. For $n\ge k\ge 1 $, the forward Green function $\Gamma(n;z)$ is measurable with respect to $  \mathcal B_k $, since the latter determines $U(\stau^{(k)})$ and all fields after generation $n$. That is not the case for $ k > n $. 

Our goal is to show that the conditional distribution of $\Gamma(n; E+ i \eta)$, conditioned on $\mathcal B_{k}$ for any $k>n$, has a bounded fractional moment, uniformly for $E+i\eta \in \C^+$.
An important role in this analysis is played by the following estimate of the conditional distribution of $h_{n}$, conditioned on $\mathcal B_{n}$. For a quick grasp of the relevance to our discussion  it is recommended to interpret it first for   $n=1$, in which case the correspondence is: 
$V= U_0, W = 0 , F=h_1$. 

\begin{lemma}  \label{lem_cond} 
Let $\{ V, W, F\}$ be independent real random variables, 
with $F$ supported in $[-1,1]$ with density $\rho$,  and  $V$ having the Cauchy probability distribution 
characterized by the density
\be 
g_\eta(v) = \frac 1 \pi \frac{\eta}{v^2 + \eta^2} \, , \qquad \eta > 0 .   
\ee 
Then the conditional probability distribution of $F$ conditioned on the value of the sum $U:= V+W+F$
satisfies for all $y\in \R$
\begin{equation} \label{eq_cond}
(1 + c_\eta)^{-2} \,  \rho(f) df \, \leq \, \mathbb{P} \Big(F \in d f\, \big\vert \,  U =y \Big)  
\, \leq \, (1+ c_\eta)^2 \,  \rho(f) df
\end{equation}
where\footnote{In equation \eqref{eq_cond}, we use a suggestive notational shortcut for the conditional distribution, conditioned on the $\sigma$-algebra generated by $U$.} 
\[
 1+c_\eta
 :=\sup_{u\in\R,\,|a|\leq1}\frac{g_\eta(u-a)}{g_\eta(u)} < \infty , 
\]
and  $\lim_{\eta \to \infty} c_\eta = 0$.
\end{lemma}  

\begin{proof}  
The triangle inequality in $\R^2$ gives
$1+c_\eta\leq(1+1/\eta)^2$.  Replacing $(u,a)$ by $(u-a,-a)$
shows that the reciprocal lower bound holds as well.  Consequently,
if $q\coloneqq g_\eta*\mathcal{L}(W)$ denotes the strictly positive density of $V+W$,
then
\begin{equation}\label{sandwich}
 (1+c_\eta)^{-1}q(y)
 \leq q(y-f)\leq(1+c_\eta)q(y),\qquad |f|\leq1.
\end{equation}
Bayes' formula reads
\[
 \frac{\mathbb P(F\in df\mid U=y)}{df}
 =\frac{\rho(f)q(y-f)}{\int_\R\rho(a)q(y-a)\,da}.
\]
Applying \eqref{sandwich} to the numerator and denominator proves
\eqref{eq_cond}.
\end{proof}

This allows us to conclude the following key lemma.
\begin{lemma}\label{lem:Gammaav}
For the Hamiltonian~\eqref{H} on the binary tree,  at all $ k> n\geq 0$, 
 $ \lambda > 0 $ and  $ s \in (0,1) $:
\begin{equation}\label{eq_telescop}
	\E\left[ \left| \Gamma(n;z)\right|^s \vert \ \mathcal{B}_{k}  \right] \leq \frac{K_s}{\lambda^s}  \quad \mbox{with} \; K_s \coloneqq \frac{(4 (1+c_1)^2 \|\rho\|_\infty )^s}{1-s} .
\end{equation}
More generally, if $\Lambda\subset\T$ is a deterministic finite or infinite vertex
set, $\ssigma\in\Lambda$, and $|\ssigma|<|\stau|$, then
\begin{equation}\label{eq:general-conditional-fractional}
 \mathbb E\left(
 \left|\bra{\ssigma}(H_\Lambda -z)^{-1}\ket{\ssigma}\right|^s
 \mathrel{\big|}\mathcal B_{\stau}\right)
 \leq \frac{K_s}{\lambda^s}.
\end{equation}
\end{lemma}
\begin{proof} 
	We recall that $  \Gamma(n;z,\omega)  $ is the diagonal Green function of the Hamiltonian's restriction  
	  to the subtree $ \T_{\stau^{(n)}} $ forward to $ \stau^{(n)} = (+, \dots , + ) \in \{-1,1\}^n $. Therefore, it suffices to establish~\eqref{eq:general-conditional-fractional}.

To gain insight on the resolvent's conditional distribution, we  split the Hamiltonian $H_\Lambda$ into a sum of terms whose defining parameters  are   
$\mathcal{B}_{\stau}$-measurable,  versus terms which are affected by the two parameters which are not. 
Conditional on all fields
except $h_k$ with $ k=|\stau|$, the relation
\[
 U(\stau)=U_0+\sum_{j<k}\tau_jh_j+ \tau_k h_k
\]
is a sum of a shift fixed by $(h_j)_{j\neq k}$, an independent standard Cauchy variable, and
$ \tau_k h_k$.  Symmetry of~$\rho$ implies that $ \tau_k h_k$ also has density $\rho$.
Lemma~\ref{lem_cond} therefore bounds its conditional density given
$\mathcal B_{\stau}$ by $(1+c_1)^2\|\rho\|_\infty $.
With the data in $\mathcal B_{\stau}$ fixed, the potential can be
written as \[ U(\ssigma')=\widetilde U(\ssigma')- \tau_k h_k D_{\stau}(\ssigma') \] with
\begin{equation}
 \widetilde U(\ssigma')
 :=U(\stau)-\sum_{j<k}\tau_jh_j
       +\sum_{\substack{j\leq|\ssigma'|\\j\ne k}}h_j\sigma'_j,
 \qquad
 D_{\stau}(\ssigma'):=
 \begin{cases}
  1,&|\ssigma'|<k,\\
  1-\tau_k\sigma'_k,&|\ssigma'|\geq k.
 \end{cases}\label{eq:conditioned-potential}
\end{equation}
Thus $0\leq D_{\stau}\leq2$, $D_{\stau}(\ssigma)=1$, and
\[
 H_\Lambda=\widetilde H_\Lambda-\lambda  \tau_k h_k D_{\stau}|_\Lambda,
 \qquad \widetilde H_\Lambda:=T_\Lambda+\lambda\widetilde U|_\Lambda.
\]
The operator $\widetilde H_\Lambda$ is self-adjoint and determined by
the conditioning data~\eqref{eq:conditioning-algebra}.  
The corresponding resolvents at  $z\in\C^+$ define 
the family of functions
\begin{equation}\label{def:Fw}
 F_z(w):=\bra{\ssigma}
 (\widetilde H_\Lambda-wD_{\stau}|_\Lambda-z)^{-1}
 \ket{\ssigma},\qquad w\in\C^+.   
\end{equation}
Note that the inverse exists and has norm at most $(\Im z)^{-1}$.  The
resolvent identity shows that $F_z$ is a Herglotz function.  To
identify its representing measure, we split off the coordinate
$\ssigma$.  Since $D_{\stau}(\ssigma)=1$, the Schur complement shows that 
\[
 F_z(w)=\left(\bra{\ssigma}\widetilde H_\Lambda\ket{\ssigma} -z-w- \langle  \ssigma | T_{\ssigma}^*  P_{\ssigma^c}
 (P_{\ssigma^c}( \widetilde H_\Lambda -w D_{\stau}) P_{\ssigma^c}  -z P_{\ssigma^c} )^{-1}   P_{\ssigma^c} T_{\ssigma} | \ssigma\rangle\right)^{-1},
\]
with $P_{\ssigma^c}$ the projection  to
the sites complementary to $\ssigma$, and the operator $ T_{\ssigma} $ contains the hopping terms from $\ssigma$ to the complement. 
In particular, $\| T_{\ssigma} \ket{\ssigma} \|^2\leq3$ and the last term in the
denominator has modulus at most $3/\Im z$, uniformly in
$w\in\C^+$.  Hence
$ \lim_{v\to\infty}vF_z(iv)=i $.
The Herglotz representation therefore takes the form
\begin{equation}\label{eq:conditional-Stieltjes}
 F_z(w)=\int_\R\frac{\nu_z(da)}{a-w},\qquad \mbox{with some $\nu_z $ with} \; \nu_z(\R)=1.
\end{equation}
The original diagonal resolvent equals $F_z(\lambda \tau_k h_k)$.
The function $F_z$ extends continuously across the real axis because
$\Im z>0$ and $D_{\stau}$ is bounded.  Applying
\eqref{frac_bound} to \eqref{eq:conditional-Stieltjes} and the
conditional density of $\tau_kh_k$, and then using Fatou's lemma at the real
boundary, proves \eqref{eq:general-conditional-fractional}.
\end{proof}

Applying \eqref{eq_telescop} to the Green function's product representation, we deduce the exponential decay which was the main goal of this section:

\begin{proof}[Proof of Theorem~\ref{G_root}]

As noted above, it suffices to prove the claim for  $ \stau^{|\ssigma|} = (+, \dots , + ) $, on which we now focus. By the factorization of the Green function~\eqref{eq:factorization}, and  repeated applications of \eqref{eq_telescop} with $ k = n+1 $ starting with $ n = 0 $, we arrive at
\begin{align}
\E\left[ \left| G(\ssigma_0 , \ssigma ; z) \right|^s \right] &=  \E\left[  \prod_{n=0}^{|\ssigma|}
{| \Gamma(n;z)|}^s   \right]  \,   
\leq   
\left(\frac{K_s}{\lambda^s}\right) \, \E\left[  \prod_{n=1}^{|\ssigma|}{| \Gamma(n;z)|}^s   \right]\notag \\ 
&\leq   \left(\frac{K_s}{\lambda^s}\right)^{j} \, \E\left[  \prod_{n=j}^{|\ssigma|}{| \Gamma(n;z)|}^s   \right]\quad  j=1,..., |\ssigma| + 1\,. 
\end{align}  
At $j= |\ssigma|+1$, for which the empty product is interpreted as $1$, the above reduces to the claimed bound.
\end{proof}   

The estimates which were presented above for pairs of configurations $\ssigma_0 , \ssigma $, which are linked by an ascending line, 
can be extended to pairs which are not in such a relation. 

\subsection{A conditional Wegner type DOS bound} 

In the next section, the following conditional  Wegner-type bound will be  used. 
It is implied rather directly by the conditioned resolvent's representation~\eqref{def:Fw} and the analysis presented in the proof of Lemma~\ref{lem:Gammaav}.  

\begin{lemma}\label{lem:condav}
For $z\in\C^+$ and $\lambda>0$,
\begin{equation}\label{eq:condav}
 \frac1\pi\mathbb E\bigl(\Im\Gamma(n;z)
                 \mid\mathcal B_{n+1}\bigr)
 \leq\frac{\| \rho \|_\infty (1+c_1)^2 }{\lambda}.
\end{equation}
More generally, for every deterministic vertex set $\Lambda\subset\T$,
$\ssigma\in\Lambda$, and $|\ssigma|<|\stau|$,
\begin{equation}\label{newWeg}
 \frac1\pi\mathbb E\left(
 \Im\bra{\ssigma}(H_\Lambda-z)^{-1}\ket{\ssigma}
 \mathrel{\big|}\mathcal B_{\stau}\right)
 \leq\frac{\| \rho \|_\infty (1+c_1)^2 }{\lambda}.
\end{equation}
Consequently, if $\mu_{\Lambda,\ssigma}$ is the spectral measure
of $H_\Lambda$ at $\ssigma$, then for every Borel set $I\subset\R$,
\begin{equation}\label{eq:conditional-spectral-measure}
 \mathbb E\bigl(\mu_{\Lambda,\ssigma}(I)
                   \mid\mathcal B_{\stau}\bigr)
 \leq\frac{\| \rho \|_\infty (1+c_1)^2 }{\lambda}|I|.
\end{equation}
\end{lemma}
\begin{proof}
We use the Herglotz representation \eqref{eq:conditional-Stieltjes} of the resolvent in~\eqref{newWeg}, viewed as a function of  $\lambda \tau_k h_k $ with $k=|\stau|$, cf.~\eqref{def:Fw}. 
Since the conditional density of $\tau_k h_k $ is bounded by $\| \rho \|_\infty (1+c_1)^2$, Fatou's lemma and an explicit integration yield 
\[
 \frac1\pi\mathbb E\bigl(\Im F_z(\lambda \tau_k h_k )
                    \mid\mathcal B_{\stau}\bigr)
 \leq\frac{\| \rho \|_\infty (1+c_1)^2}{\pi\lambda}
       \int_\R\Im F_z(u)\,du
 =\frac{\| \rho \|_\infty (1+c_1)^2}{\lambda}.
\]
This proves \eqref{newWeg} and its forward-subtree specialization
\eqref{eq:condav}.  Integrating against a nonnegative continuous
function of compact support in the energy variable and using the
Poisson approximation to the identity proves
\eqref{eq:conditional-spectral-measure}.
\end{proof}

\section{Spectral and dynamical localization}\label{sec:proofdynloc}

\subsection{The eigenfunction correlator} \label{Sec_EC}

The eigenfunction correlator is a natural tool for expressing bounds which imply spectral and dynamical localization of a self-adjoint operator $H$ acting in $\ell^2(\G)$ over the vertex set $ \G $ of a graph.  For an open set $I\subset\R$, it can be written as
\begin{equation}\label{EC_def}
 Q(x,y,I)=\sup_{\substack{f\in C_c(I)\\\|f\|_\infty\leq1}}
 \big|\langle x|f(H)|y\rangle\big|\leq1 ,
\end{equation}
i.e., it is the total variation of the off-diagonal spectral measure associated with $x,y \in \G$.
The same supremum is obtained over bounded Borel functions satisfying $f=\1_I f$ and $\|f\|_\infty\leq1$. In particular,
\begin{equation}\label{eq:keydynloc}
    \sup_{u\in\R}|\langle x|e^{-iuH}\1_I(H)|y\rangle|\leq Q(x,y,I) .
\end{equation}
For random operators, we will estimate the expectation of this kernel.

When $\G$ is finite, we also use its interpolated version~\cite{Ai94,AiWa_book}, with $0<\bt\leq1$:
\begin{equation}\label{eq:Qdef}
 Q(y,x,I,\bt):=\sum_{E_\alpha\in\sigma(H)\cap I}
 \langle y|P_\alpha|y\rangle^{1-\bt}
 \big|\langle y|P_\alpha|x\rangle\big|^{\bt}\in[0,1].
\end{equation}
Here $P_\alpha$ is the spectral projection of $ H $ associated with the distinct eigenvalue $E_\alpha$; summands with $P_\alpha\ket{y}=0$ are defined to be zero. These kernels satisfy
\begin{equation}\label{upper:lower}
 Q(x,y,I)=Q(x,y,I,1)
 \leq\sqrt{Q(x,y,I,\bt)Q(y,x,I,\bt)},\qquad 0<\bt\leq1.
\end{equation}
We pass to infinite systems using lower semicontinuity: if $H_L$ converges to $H$ in the strong-resolvent sense, then for every open $I\subset\R$,
\begin{equation}\label{eq:lowersemi}
 Q(x,y,I)\leq\liminf_{L\to\infty}Q_L(x,y,I).
\end{equation}

In describing the general properties of this kernel, we focus now on operators of the form $   H = T + V $ with $ T $ an arbitrary bounded, self-adjoint operator in  $\ell^2(\G)$, and 
$ V $ the multiplication operator corresponding to realizations of a random potential.

The kernel~\eqref{EC_def} was considered in the early work of H. Kunz and B. Souillard~\cite{KS80} on the one-dimensional  Anderson model.  In \cite{Ai94, ASFH01} it was upper bounded in terms of the Green function's fractional moments, which allowed to establish through such means dynamical localization under strong disorder.  A key role in the argument was played by the local variability of the single-site random potentials,  for each point of the configuration space conditioned on the rest.  Alas, in the case of multi-particle interaction  that condition is not satisfied, see also~\cite{AiWa09}.    

To bypass this limitation, we present next a criterion which allows us to extend the approach developed in the above works and apply it more broadly, including to the system discussed here.  
In its statement,     
 for subsets $ B \subset \G $ we denote by $ H_B $ the restriction of $H$ to $ \ell^2(B) $, with 
\be 
\langle x | H_B | x' \rangle = \begin{cases}  \langle x | H | x' \rangle,  & \mbox{if} \;  x, x' \in B , \\
									0 & \mbox{else.}
					\end{cases}
\ee 
We allow $\mathcal A_B$ to be any sub-$\sigma$-algebra with respect to which $H_B$ is measurable.

Following is a relevant bound, along lines that were initiated in \cite{AENSS06}  and more recently advanced and applied to random unitary walks \cite{JSW26}.

\begin{proposition}\label{prop:EFC} 
Let $H=T+V$ be a self-adjoint operator on $\ell^2(\G)$,  with $V$ a random potential on a finite graph $\G$.
If for some  $ B \subsetneq \G $ and a pair of sites  $x\in B$, $y\in \G\setminus B$,  
the conditional expectation of the spectral measure $ \mu_y(I) $ associated with $ H $ 
and  the unit vector $ \ket{y} \in \ell^2(\G)$ is uniformly bounded, i.e. almost surely,
\begin{equation}\label{localsa}
 \E\big[\mu_y(J)\mid\mathcal A_B\big]\leq C|J|
 \quad\hbox{for every Borel set }J\subset I.
\end{equation}
Then, for any bounded, open interval $I\subset\R$, any $0<s<1$ and $0<\bt\leq s/(1+s)$,
\begin{equation}\label{eq:prop}
 \E Q(y,x,I,\bt)\leq C^{\bt/s}
 \sum_{\substack{x'\in B\\y'\notin B}}|\langle x'|T|y'\rangle|^{\bt}
 \liminf_{\eps\downarrow0}
 \left(\int_I\E\big|\langle x|(H_B-E-i\eps)^{-1}|x'\rangle\big|^s\,dE\right)^{\bt/s}.
\end{equation}
\end{proposition}

To avoid disruption of the argument's flow, the proof, which follows that in \cite{JSW26}, is presented in Appendix~\ref{App_ECbound}.

\subsection{Dynamical localization at strong disorder }

Following is our main result on localization. 
\begin{theorem}\label{cor:dynloc}
For the random operator $H= H(\lambda, \omega)$, introduced in \eqref{H}, 
there exists $ \lambda_{loc} \in (0,\infty) $ such that for all $ \lambda > \lambda_{loc} $ the spectral 
measures associated with  local vectors $ \ket{\ssigma} \in \ell^2(\T) $ and the 
Hamiltonian~\eqref{H} are all  almost surely pure point.  Furthermore, in this range of 
$\lambda$ the system exhibits complete dynamical localization in the sense that 
	\begin{equation}\label{dynloc}
		\sum_{\stau \in \T } 2^{\delta(\lambda) (| \stau| -|\ssigma|)} \ \E\Big[ Q(\ssigma,\stau,\R)^2 \big] < \infty  
	\end{equation}
	at some  $ \delta(\lambda) > 0 $. 
\end{theorem}
\begin{proof}
The assertion about the nature of the spectrum follows from~\eqref{dynloc} and the RAGE theorem~(cf.~\cite{CFKS,AiWa_book}). 

Since the contribution to the sum~\eqref{dynloc} from $ |\stau | \leq |\ssigma| $ 
is a finite collection of bounded terms, it suffices for a proof of~\eqref{dynloc} to restrict our attention to  $ |\stau | > |\ssigma| $. We proceed in two steps.

In the first step we show that for any  
bounded interval $ I \subset \mathbb{R} $  
\begin{equation}\label{eq:partIEFC}
    \E Q(\ssigma,\stau,I)^2 \leq (C_\lambda   \, |I|)^{\bt/s} \left( \frac{K_s^{\bt/s} }{\lambda^\bt } \right)^{|\stau| - |\ssigma|} , \qquad C_\lambda \coloneqq \frac{\|\rho\|_\infty(1+c_1)^2}{ \lambda}, 
\end{equation}
with $ \bt < s < 1 $ and $0< \bt\le s/(1+s) $ as in  Proposition~\ref{prop:EFC}. 
In order to apply Proposition~\ref{prop:EFC} to the eigenfunction correlator $ Q(\ssigma,\stau,I) $ with $ \ssigma \in \T  $ fixed and $ \stau \in \T  $ such that $ |\stau | > |\ssigma | $, we first apply~\eqref{eq:lowersemi} to 
restrict to a finite binary tree $ \T_L $ with $ L \geq |\stau |  $ generations. We then apply~\eqref{upper:lower} with $ y= \ssigma $ and drop the second factor using $ Q_L(\stau,\ssigma ; I , \bt) \leq 1 $:
\begin{equation}
	 Q_L(\ssigma,\stau;I)^2  \leq   Q_L(\ssigma,\stau;I,\bt)  .
\end{equation}
We now employ Proposition~\ref{prop:EFC} with $ B = \T_{L,\stau'} $, the part of $\T_L$ forward of $\stau'$. The latter is the unique vertex in generation $ |\ssigma | + 1 $ which lies on the unique path connecting $ \stau $ and $ \ssigma $.  This requires cutting only one edge, the one between $\stau'$ and its predecessor $\ssigma' $, which is in the same generation as $ \ssigma $, cf.~Figure~\ref{fig:efcorbew}.

\begin{figure}[htbp]
\centering
\includegraphics[width=0.6\textwidth]{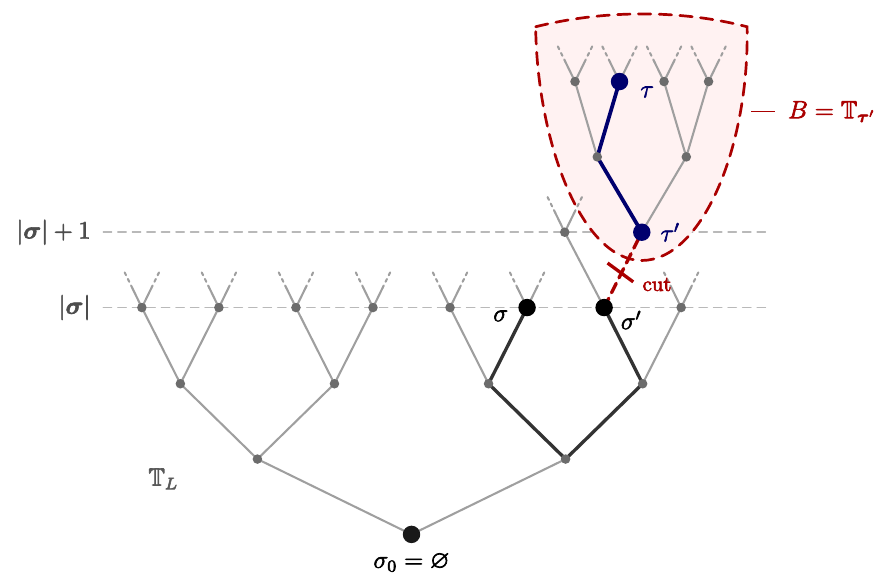}
\caption{The cut used in the proof of Theorem~\ref{cor:dynloc}: the edge between $\ssigma'$ and $\stau'$ is removed, and $B=\T_{\stau'}$ (the subscript $L$ being omitted here). }
\label{fig:efcorbew}
\end{figure}

For the application of Proposition~\ref{prop:EFC}, we take $\mathcal A_B=\sigma\big(U(\stau'),(h_j)_{j>|\stau'|}\big)$, so that $H_{\T_{L,\stau'}}(\lambda,\omega)$ is $\mathcal A_B$-measurable.  The required condition~\eqref{localsa} on the respective spectral measure  $ \mu^{(L)}_{\ssigma} $ follows from  Lemma~\ref{lem:condav}:
\[
 \E\big[\mu^{(L)}_{\ssigma}(J)\mid\mathcal A_B\big]\leq C_\lambda |J|
 \quad\hbox{for every Borel set }J\subset\R.
\]
Consequently, Proposition~\ref{prop:EFC} yields
\begin{align}
	\E Q_L(\ssigma,\stau;I,\bt)  & \leq C_\lambda^{\bt/s} \liminf_{\eps \downarrow 0} \left(  \int_I \E \left| \langle \stau' \vert (H_{\T_{L,\stau'} } - E - i \varepsilon )^{-1} \vert \stau \rangle \right|^s dE \right)^{\frac{\bt}{s}} \notag \\
		& \leq C_\lambda^{\bt/s} \, |I|^{\bt/s} \left( \frac{K_s^{\bt/s} }{\lambda^\bt } \right)^{|\stau|- |\ssigma|}. \label{eq:applGreendec} 
\end{align}
The last inequality follows from the fact that the Green function associated with the subtree $\T_{L,\stau'} $ (denoted $\T_{\stau'}$ in Figure~\ref{fig:efcorbew}) equals the Green function on a shortened value $L' = L - |\stau'| $ of the original tree $ \T_{L'} $ at a shifted value  $ S^{|\stau'|} \h $ of the field and a shifted energy. The estimate~\eqref{eq:applGreendec} thus follows from~\eqref{eq:decayGreen}, since the latter is uniform in the energy. Here one first conditions on $h_1,\dots,h_{|\stau'|}$: this leaves $U_0$ standard Cauchy and the field $S^{|\stau'|}\h$ unaffected, so that $U(\stau')$ is a Cauchy variable shifted by a fixed amount, which only shifts the energy. Taking the limit $ L \to \infty $ and using Fatou's lemma, finishes the proof of~\eqref{eq:partIEFC}.

In the second step, we remove the restriction to a bounded energy interval $ I $. Note that  for every bounded Borel function $f$ with $\|f\|_\infty\leq1$ and every $R>0$, the spectral theorem and Cauchy--Schwarz guarantee that 
$
 |\langle\ssigma|f(H)\1[|H|\geq R]|\stau\rangle|^2
 \leq\langle\ssigma|\1[|H|\geq R]|\ssigma\rangle $. 
Moreover, for $ p \in (0,1) $ the Markov inequality yields
\begin{align*}
 \E\langle\ssigma|\1[|H|\geq R]|\ssigma\rangle
 &\leq R^{-p}\E\langle\ssigma||H|^p|\ssigma\rangle\\
 &\leq R^{-p}\E\big(\lambda^2U(\ssigma)^2+3\big)^{p/2}
 =:R^{-p}M_{\lambda,p}(\ssigma).
\end{align*}
The quantity $M_{\lambda,p}(\ssigma)$ is finite since the Cauchy variable $U_0$ has finite moments of orders $p<1$, and the remaining sum in $U(\ssigma)$ is bounded for fixed $\ssigma$.
Splitting the spectral measure into $(-R,R)$ and its complement, and employing~\eqref{eq:partIEFC}, gives
\[
 \E Q(\ssigma,\stau,\R)^2
 \leq2(2C_\lambda R)^{\bt/s}\left( \frac{K_s^{\bt/s} }{\lambda^\bt } \right)^{|\stau| - |\ssigma|}
       +2R^{-p}M_{\lambda,p}(\ssigma).
\]
When $\lambda > K_s^{1/s} $, we choose $R=( K_s/\lambda^s)^{(|\ssigma|-|\stau|)\bt/(\bt+sp)}$. Then for every fixed $\ssigma$ there is some $C_{\lambda,p,s,\bt}(\ssigma) < \infty $ such that for all $ |\stau|> |\ssigma|  $:
\[
 \E Q(\ssigma,\stau,\R)^2
 \leq C_{\lambda,p,s,\bt}(\ssigma)\, \alpha_\lambda^{|\stau|-|\ssigma|} , \qquad \mbox{with}\quad
 \alpha_\lambda \coloneqq \left( \frac{K_s}{\lambda^s}\right)^{\frac{p\bt}{\bt + ps}} . 
\]
If we choose $\lambda_{loc}$ so large that $\alpha_\lambda<1/2$ for all $\lambda>\lambda_{loc}$, and then choose $\delta(\lambda)>0$ with $2^{1+\delta(\lambda)}\alpha_\lambda<1$, the claim~\eqref{dynloc} follows, since generation $ n$ contains $ 2^n $ vertices.
\end{proof}

We finally record the proof of the main localization result. 
\begin{proof}[Proof of Theorem~\ref{thm_3}] 
The assertions follow from Theorem~\ref{cor:dynloc} and~\eqref{eq:keydynloc}. 
\end{proof}

\section{Stability of the ac\ spectrum under weak disorder} \label{sec:Im}

\subsection{The goal} 

In this section we prove that at small  disorder 
$\Sigma^{\text{ac}}(H(\lambda,\h, U_0)) = \R$ almost surely, as stated in Theorem~\ref{thm_4}. In view of the ac null-full dichotomy of Theorem~\ref{thm_2},  it suffices to establish that for small enough $\lambda>0$ the disorder average of the ac density of $  \widehat H(\lambda,\mathbf{h}) = H(\lambda,\mathbf{h},0) $ (at $U_0 = 0$) at the root is strictly positive over a positive measure subset of $\R$.  This readily follows from the statement: 
\be \label{ACpositivity}
\lim_{\lambda \to 0}\,  \mathbb{E}\left( \int_{|E|< 2\sqrt 2}  \Im  \bra{\ssigma_0} \left(\widehat H(\lambda,\mathbf{h})-(E+i0)\right)^{-1} \ket{\ssigma_0} dE \right) >  0 
\ee
for which we prove Theorem~\ref{thm:distfree} below.  

We derive \eqref{ACpositivity} by proving a bit more:  the above limit equals $\pi$, as in the limiting case $\lambda =0$ at which the Hamiltonian  consists of just the kinetic term.       
 Since the argument involves a number of steps, we start with a rough outline of the strategy.

\subsection{Significance of the resolvent's fluctuations} \label{ss:outline} 

Our analysis focuses on the root's resolvent:
\begin{equation}\label{eq:hGamma}
    \hGamma_\lambda(z,\mathbf{h}) := \Gamma_\lambda(\ssigma_0;z,\mathbf{h}, 0) = 
    \bra{\ssigma_0} \left(\widehat H(\lambda,\mathbf{h})-z\right)^{-1} \ket{\ssigma_0} .
\end{equation}
The Schur complement at the root gives the central recursion relation (cf.~\cite{AAT,K98,ASW06})
\begin{equation}\label{hGamma_recursion}
 \hGamma_\lambda(z,\h)
 =-\left[z+\hGamma_\lambda(z-\lambda h_1,S\h)
              +\hGamma_\lambda(z+\lambda h_1,S\h)\right]^{-1}.
\end{equation}
For $\lambda=0$, this reduces to
\begin{equation}\label{recursion_0}
\hGamma_0(z) \, = \, - \frac{1}{z + 2\,\hGamma_0(z)} \, ,
\end{equation}
i.e. the quadratic equation $2\,\hGamma^2 + z\, \hGamma + 1 = 0$.  
Its solution for $z=E+i\eta$ (at $\eta >0$) is the $\C^+$ value  
$\hGamma_0(z)=[-z+(z^2-8)^{1/2}]/4$ with
\begin{equation}\label{hGamma0_sol}
\Im \hGamma_0(E+i0) = \frac14\sqrt{8-E^2}>0, \quad \mbox{for $|E| < 2\sqrt 2$} \,.
\end{equation}

At this point, it is of relevance to observe that at $\lambda = \eta =0$ 
the distributional version of \eqref{recursion_0}, 
\be \label{recursion_distr}
\Gamma \, \overset{\mathcal D}{=} \, - \frac{1}{E + \Gamma' + \Gamma''} \, , \qquad \mbox{with $\Gamma', \Gamma''$ independent copies of $\Gamma$,}
\ee
admits two distinct solutions, which differ over the energy range $|E|<2\sqrt 2$:
\begin{enumerate}[label=\alph*)]
\item the non-random $\C^+$ valued function described above, and
\item a real-valued random variable of Cauchy distribution whose ``complex barycenter'' (as defined in~\cite{AiWa_Cauchy15}) equals the above constant complex solution.
\end{enumerate}
That b) is a solution follows from the closure of the Cauchy family under the operations in \eqref{recursion_distr}.  More explicitly, the sum of independent Cauchy variables is Cauchy distributed with the sum of the barycenters, and an orientation-preserving real M\"obius transformation maps the Cauchy distribution of barycenter $\zeta$ to that of barycenter given by the image of $\zeta$.  Hence a Cauchy variable solves \eqref{recursion_distr} if and only if its barycenter solves \eqref{recursion_0} at $z=E$.  
For $|E|\ge2\sqrt2$, this Cauchy family degenerates to the point mass at the physical boundary value $\hGamma_0(E+i0)$.

While both solutions are compatible with the recursion relation it is the first that describes the spectrum of the infinite tree.  The second (b) is the limiting distribution, 
of the real-valued resolvent at the root of finite but exceedingly deep trees, averaged over energy windows of  width in the range $ 1 \gg W \gg L^{-1}$,  i.e. the spectrum observed in the reversed order of limits:   first $\eta\to 0$ and only then the depth $L\to \infty $.  

Learning from the comparison of the two, the path we take to the proof of stability of the ac spectrum (in which we follow~\cite{ASW06}) 
 is to focus on the spread of the distribution of 
 $\hGamma_\lambda(E+i\eta)$ and prove that in the relevant limit, it tends to zero.  That limit is, first $L\to \infty$, then $\eta \to 0$ and finally $\lambda \to 0$.  

In the single-particle case~\cite{ASW06}, it was simpler to first establish the vanishing of the fluctuations in  $\Im \hGamma(E+i0, \omega)$, starting with its logarithm.  
Likewise, we consider here   the difference   
\begin{equation}\label{def:F}
    \mathcal{F}_\lambda(z,\mathbf{h}) := \ln \hGamma_\lambda(z,\mathbf{h}) - \ln \hGamma_0(z)  ,
\end{equation}
which defines a family of random holomorphic functions on the upper half-plane, $z \in \C^+$.
However, there are also significant differences between the cases.  
 
The first is the lack of independence in the terms in the recursion relation~\eqref{hGamma_recursion}  of the many-particle system. The second is that the relevant energy {\it is not constant}.  In \eqref{hGamma_recursion} the forward resolvents are evaluated at the shifted energies $z \pm \lambda h_1$, and under iteration the energies keep spreading.  Consequently, instead of carrying the discussion at fixed energy, we focus on energy-integrated statements, as in  \eqref{goal_sec5} below.  
In line with that, the main result in this section is the following $L^1$-continuity under the joint probability and Lebesgue average.
\begin{theorem}\label{thm:distfree}
For any compact interval $ K\subset(-2\sqrt2,2\sqrt2) $:
\begin{enumerate}
    \item 
The difference~\eqref{def:F} vanishes in the $L^1$-sense:
     \begin{equation}   \label{eq:L1F}
\lim_{\lambda \to 0} \limsup_{\eta \downarrow 0} \mathbb{E} \left( \int_K \left| \mathcal{F}_\lambda(E+i\eta) \right| \ dE \right) = 0 .
\end{equation}
\item The density of the absolutely continuous component of the root's spectral measure of $ \widehat H(\lambda,\mathbf{h}) $  satisfies:
    \begin{equation}\label{goal_sec5}
        \lim_{\lambda \downarrow 0} \mathbb{E} \left(\int_{|E|\leq 2\sqrt 2} \left| \Im \hGamma_\lambda(E+i0)- \Im \hGamma_0(E+i0) \right| dE\right) = 0 .
    \end{equation}
\end{enumerate}
\end{theorem}
The theorem is analogous to the one-particle statement \cite[Thm.~1.1]{ASW06}, 
 and its proof is largely inspired by the arguments of~\cite{ASW06}.
 Once established, \eqref{goal_sec5} implies \eqref{ACpositivity}, with the limit equal to $\pi$.

\subsection{Step 1:  The key identity}  Taking the imaginary part of the recursion relation~\eqref{hGamma_recursion}, and then the logarithm, one obtains the exact relation
\begin{equation}\label{identities}
2\mathcal L_\lambda=\mathcal D_\lambda+\mathcal R_\lambda , 
\end{equation}
which links the following main players in our analysis:
\begin{align}
    \mathcal L_\lambda &: =-\ln(\sqrt2\,|\hGamma_\lambda|),
\\
\mathcal D_\lambda
&: =\ln\frac{\eta+ \exp(u_\lambda^+) + \exp(u_\lambda^-)}
 {2\sqrt{\exp(u_\lambda^+) \exp(u_\lambda^-)}}\ge0,\\
\mathcal R_\lambda
&:=\tfrac12\bigl( u_\lambda^+ + u_\lambda^-\bigr)-u_\lambda .
\label{def:R}
\end{align}
The means of the above quantities will be denoted by
\begin{align}
    & L_\lambda := \mathbb{E}\left[ \mathcal L_\lambda \right], \quad D_\lambda := \mathbb{E}\left[ \mathcal D_\lambda \right], \quad R_\lambda := \mathbb{E}\left[ \mathcal R_\lambda \right] .  
\end{align}
Here and in the following we drop the dependence on $ z $, $ \mathbf{h} $, and abbreviate
$$
u_\lambda(z,\mathbf{h})  :=\ln\Im\hGamma_\lambda(z,\mathbf{h}) , \qquad u_\lambda^\pm(z,\mathbf{h}) := u_\lambda(z\pm\lambda h_1,S\mathbf{h}) .
$$

As in~\cite{ASW06}, 
an intermediate goal is to show the asymptotic vanishing of $\mathcal D_\lambda$ which measures the discrepancy between the imaginary parts of the two forward resolvents.  It is non-negative by the arithmetic-geometric mean inequality, and thus its  average $D_\lambda$ provides significant information.   
Its vanishing is the key step in our proof of the resolvent's distributional convergence to a non-fluctuating function.

\noindent {\it Further differences from the one-particle case:}  

$\bullet$ In the one-particle case, the mean $\E\left(\mathcal R_\lambda \right)$ vanishes by the stationarity of the distribution; here, due to the energy spread, that is no longer the case.  

$\bullet$  The proof of the asymptotic vanishing of  $\E\left(\mathcal L_\lambda\right)$ is not as simple as the Lyapunov exponent argument in~\cite{ASW06}.  
Still, we note that
$
\Re  \mathcal{F}_\lambda = 
\mathcal{L}_0 - \mathcal{L}_\lambda 
$
and
\begin{equation}\label{eq:L00}
    \mathcal L_0(E+i0)=0 \quad \mbox{for all $ E \in (-2\sqrt{2}, 2\sqrt{2} ) $},
\end{equation}
so that the averaged vanishing of $\mathcal L_\lambda$ is equivalent to that of $\Re\mathcal F_\lambda$.

\subsection{Step 2: energy averages of $\mathcal F_\lambda$ and $\mathcal L_\lambda$}\label{ss:wcL}
We first establish the distributional
 continuity of the logarithmic difference on the unperturbed spectrum.  The bound holds uniformly in  $\mathbf{h} \in [-1,1]^\mathbb{N}$, and is derived through a Helffer--Sj\"ostrand-type almost analytic extension.
\begin{proposition}\label{prop:L}
    For every real $\varphi\in C_c^\infty((-2\sqrt2,2\sqrt2))$ there is $ C_\varphi \in (0,\infty ) $ such that for any $ \eta \in (0,1], \lambda > 0 $:
\begin{equation}\label{smooth}
 \begin{split}
 \sup_{\mathbf{h} \in [-1,1]^\mathbb{N}} \left| \int \varphi(E) \  \mathcal{F}_\lambda(E+i\eta,\mathbf{h}) \ dE \right| \leq C_\varphi \, \lambda^2 , \\
\qquad \; \sup_{\mathbf{h} \in [-1,1]^\mathbb{N}} \left|\int\varphi(E) \ \mathcal L_\lambda(E+i\eta,\mathbf{h})\,dE\right|
\le C_\varphi\, (\lambda^2+\eta).
\end{split}
\end{equation}
\end{proposition}
The same bound also applies to the average $ L_\lambda = \mathbb{E} \mathcal{L}_\lambda $. Note that the second statement also expresses continuity thanks to~\eqref{eq:L00}.
\begin{proof}[Proof of Proposition~\ref{prop:L}]
Integrating the derivative of the logarithm  gives
\begin{align}\label{loggrowth}
 |\mathcal{F}_\lambda(E+i\eta,\mathbf{h})|   
& = \left|\hGamma_\lambda(E+i\eta,\mathbf{h})-\hGamma_0(E+i\eta)\right| \left|\int_0^1  \frac{ds}{s\hGamma_\lambda(E+i\eta,\mathbf{h})+(1-s)\hGamma_0(E+i\eta) }\right| \notag \\
& \leq \frac{\lambda^2}{\eta^3} \frac{1}{c \eta } = \frac{\lambda^2}{c \eta^4} . 
\end{align}
The estimate is \eqref{B2} together with~\eqref{eq:apriori} which implies the lower bound 
$\Im\hGamma_\lambda(E+i\eta),
 \Im\hGamma_0(E+i\eta)\ge c\,\eta $ for all $0<\eta\le2$ and  $ E \in [-2\sqrt{2},2\sqrt{2} ] $, with some positive constant $ c > 0 $.
 
The main idea is to deform the real integration in~\eqref{smooth} into the upper-half plane. To do so, we first extend $\varphi $ almost-analytically to $ t\geq 0 $ by 
\[
\varphi(E+it):=\chi(t)\sum_{k=0}^4\frac{(it)^k}{k!}\varphi^{(k)}(E),
\]
where, in this paragraph, $\chi$ is a smooth cutoff equal to
one near zero and zero for $t\ge1$. This extension has compact support and its antiholomorphic derivative $ \overline{\partial} = \partial_E + i \partial_t $ is bounded by
$ \big| \overline{\partial} \ \varphi(E+it)\big|
\le c_\varphi t^4 $ with some $c_\varphi \in (0,\infty) $. Since $z \mapsto \mathcal{F}_\lambda(z,\mathbf{h})$ is holomorphic on the upper half plane, the Cauchy-Green formula hence yields for any rectangle $ \Omega $, whose bottom lies on the real axis and whose other three sides are outside the support of $ \varphi $:
\begin{equation*}
    \int \varphi(E)\  \mathcal{F}_\lambda(E+i\eta) dE = \int_{\partial \Omega} \varphi(z)\  \mathcal{F}_\lambda(z+i\eta) dz = i \int_{\Omega} \mathcal{F}_\lambda(E+it+i\eta) \   \overline{\partial}\varphi(E+it) \ dEdt 
\end{equation*}
Inserting the bound~\eqref{loggrowth} yields the first bound in the claim~\eqref{smooth}:
\begin{equation}
    \left| \int \varphi(E) \  \mathcal{F}_\lambda(E+i\eta,\mathbf{h}) \ dE \right| \leq c_\varphi \lambda^2 \left(1+\int_0^1\frac{t^4}{(t+\eta)^4}\,dt\right)
 \le C_\varphi\lambda^2 .
\end{equation}
The bound is uniform for $0<\eta\le1$. Taking real parts bounds the
integral of $\mathcal L_\lambda-\mathcal L_0$. 
On the compact support of $\varphi$, the function $ E \mapsto L_0(E+i\eta) $ 
is non-negative and bounded by some constant times $ \eta $ uniformly on the support.
Combining the two bounds concludes the proof of~\eqref{smooth}.
\end{proof}

\subsection{Step 3: remainder $\mathcal R_\lambda$ and its control by $\mathcal D_\lambda$}\label{ss:remainder}

Both $\mathcal D_\lambda$ and the mean of $\mathcal R_\lambda$ can be expressed in terms of averages over the energy shifts $a=\lambda h_1$.  We write $(x+y)/(2\sqrt{xy})
=\cosh((\ln x-\ln y)/2)$ 
for $x,y>0 $ and drop $\eta$ in
$\mathcal D_\lambda$ to arrive at:
\begin{equation}\label{gap}
D_\lambda(z)\ge \int 
 \mathbb E\ln\cosh\left(\frac{\Delta_{\lambda h} u_\lambda(z)}2\right) \rho(h) \ dh \quad\mbox{with}\quad \Delta_a u_\lambda(z) := u_\lambda(z+a) - u_\lambda(z-a) .
\end{equation}
Here independence of $h_1$ and $S\mathbf{h} = (h_2,h_3,\dots )$, and equality of the laws
of $S\mathbf{h}$ and $\mathbf{h}$, were used. The same facts and
symmetry of the distribution $\rho$ also yield 
\begin{equation}\label{remainder}
R_\lambda(z)=\int_{-1}^1\rho(h)
 \bigl[\mathbb E u_\lambda(z+\lambda h)-\mathbb E u_\lambda(z)\bigr]\,dh.
\end{equation}
To bound $ R_\lambda $ in terms of $ D_\lambda $, the following representation will be crucial. 
\begin{lemma}
For any bounded, exponentially decaying $ \chi: \mathbb{R} \to \mathbb{R} $ at all $ \lambda , \eta > 0 $:
\begin{equation}\label{dirichlet}
\int\chi(E)R_\lambda(E+i\eta)\,dE
=-\frac12\int_{-1}^1\rho(h)\int
 (\Delta_{\lambda h/2}\chi)(E)
 (\Delta_{\lambda h/2}\mathbb E u_\lambda)(E+i\eta)\,dE\,dh.
\end{equation}
\end{lemma}
\begin{proof}
The apriori bounds~\eqref{eq:apriori} guarantee that $ \chi R_\lambda $ is integrable on $ \mathbb{R} $. Abbreviating $ U_\lambda := \mathbb{E} u_\lambda $, expansion and
translation of the symmetric differences $ \Delta_a $ yields the identity
\[
\int(\Delta_a\chi)(E)(\Delta_a U_\lambda)(E+i\eta)\,dE
=\int\chi(E)\bigl[2U_\lambda(E+i\eta)
 -U_\lambda(E+2a+i\eta)-U_\lambda(E-2a+i\eta)\bigr]\,dE.
\]
Setting $a=\lambda h/2$, the claim follows by integrating against $\rho(h)\,dh$ and using the symmetry of its distribution.  
\end{proof}

Subsequently, it will be convenient to choose $f\in C_c^\infty((-2\sqrt2,2\sqrt2))$, with $0\le f\le1$ and
$f=1$ on the interval $K$ of Theorem~\ref{thm:distfree}, and define
\begin{equation}\label{weight}
\chi(E):=f(E)^2+A_{K,\rho}\lambda^2 w(E),
\qquad w(E) \coloneqq e^{-\sqrt{1+E^2}}.
\end{equation}
For any prescribed $\varepsilon >0$, the coefficient
$A_{K,\rho} > 0 $ can be chosen sufficiently large so that, for all
sufficiently small $\lambda>0$,
\begin{equation}\label{relativeweight}
\begin{split}
\chi(E+b)\le2\chi(E)
       \quad &\mbox{for all $ E\in\R,\ |b|\le 4\lambda$,}\\
|\Delta_a\chi(E)|\le\varepsilon \ \chi(E)
       \quad &\mbox{for all $ E\in\R,\ |a|\le\lambda/2$,}\\
\int\frac{|\Delta_a\chi(E)|^2}{\chi(E)}\,dE
       \le C_{K,\rho}\lambda^2
       \quad &\mbox{for all $|a|\le\lambda/2$.}
\end{split}
\end{equation}
Here and below the choices of coefficients such as $ C_{K,\rho} $ are independent of $\eta$. The above inequalities use the facts that (i)~on a fixed compact neighborhood of $\operatorname{supp}f$, $w$ is
bounded below and $f$ is Lipschitz, and (ii)~$|\ln w(E+b)-\ln w(E)|\le|b|$ everywhere. This implies
\[
\sup_{E,\,|b|\le4\lambda}
\left|\sqrt{\frac{\chi(E+b)}{\chi(E)}}-1\right|
\le C_f A_{K,\rho}^{-1/2}+e^{2\lambda}-1.
\]
The right side can be made arbitrarily small by first choosing $A_{K,\rho}$ large
and then restricting $\lambda$. For the last estimate in~\eqref{relativeweight}, we start from 
\[ |\Delta_a\chi(E)|^2 = \big| \int_{-|a|}^{|a|} \chi'(E+t) dt \big|^2 \leq  \int_{-|a|}^{|a|} \frac{\chi'(E+t)^2}{ \chi(E+t)} dt  \ \int_{-|a|}^{|a|}  \chi(E+t) dt \]
by the 
Cauchy-Schwarz inequality. The first
estimate in \eqref{relativeweight} bounds the last term in terms of $ \chi(E) $.
To estimate the first term, we differentiate to conclude 
$ |\chi'|^2 \leq 8 |f'|^2 f^2 + 2 A_{K,\rho}^2 \lambda^4 |w'|^2 \leq ( 8 |f'|^2 +2 A_{K,\rho}\lambda^2 |w'|^2/w  ) \chi $, which in turn  implies
\[
\int\frac{|\Delta_a\chi(E)|^2}{\chi(E)}\,dE
       \le 8 a^2 \left( 8 \int |f'(E)|^2 dE + 2 A_{K,\rho}\lambda^2  \int \frac{w'(E)^2}{w(E)} dE \right) ,
\]
and hence the last inequality in~\eqref{relativeweight}.

The next lemma converts the averaged increment bound~\eqref{gap}
into uniform control of energy shifts of size at most $\lambda$.
\begin{lemma}\label{lem:weightedshifts}
Fix $\lambda,\eta>0$. Suppose that $\chi:\R\to(0,\infty)$ is
measurable and satisfies the first estimate in~\eqref{relativeweight}.
There is a finite constant $C_\rho$, independent of $\chi,\lambda,\eta$,
such that
\begin{equation}\label{weightedshiftcontrol}
\int\mathbb E\int\chi(E) \
 \ln\cosh\Bigl(\tfrac{1}{2} \Delta_{\lambda h/2}u_\lambda(E+i\eta)\Bigr)\,dE\,\rho(h)\, dh
\le 2 \sup_{|a|\le\lambda}J_\chi(a) \leq C_\rho \int_\R\chi(E)D_\lambda(E+i\eta)\,dE \, , 
\end{equation}
where
\[
J_\chi(a)\coloneqq\mathbb E\int_\R\chi(E)
 \ln\cosh\bigl(\frac{u_\lambda(E+a+i\eta)-u_\lambda(E+i\eta)}{2} \bigr)\,dE.
\] 
\end{lemma}
\begin{proof}
The first inequality results from translating $E$ by $\lambda h/2$ in the integral and using~\eqref{relativeweight}, which bounds the left side in~\eqref{weightedshiftcontrol} by
\[
2\int\rho(h) J_\chi(\lambda h)\,dh
\le2\sup_{|a|\le\lambda}J_\chi(a) , 
\]
For a proof of the remaining inequality, 
we start with the estimate
\begin{equation}\label{phitriangle}
\Phi(s+t)\le2\Phi(s)+2\Phi(t), \qquad \mbox{for} \quad \Phi(t)\coloneqq \ln\cosh(t/2) , 
\end{equation}
which follows from
$\cosh(x+y)\le2\cosh x\cosh y-1\le\cosh^2x\cosh^2y$.
For an application to $ J_\chi $, we
split the increment from $E$ to $E+a$ at $E+b$. Translating the energy variable in the term
with displacement $a-b$ and using the first inequality in~\eqref{relativeweight} yields
\begin{equation}\label{eq:increment-comparison}
J_\chi(a)\le2J_\chi(b)+4J_\chi(a-b),\qquad |b|\le2\lambda.
\end{equation}
Multiplying this inequality by $p_\lambda(b)p_\lambda(a-b)$ with $ p_\lambda(a)\coloneqq (2\lambda)^{-1}\rho(a/(2\lambda)) $
and integrating over $b$ 
gives
\be\label{eq:comp0}
(p_\lambda*p_\lambda)(a)J_\chi(a)\le6\|p_\lambda\|_\infty  \int_\R p_\lambda(b)J_\chi(b)\,db \le12\|p_\lambda\|_\infty \int_\R\chi(E)D_\lambda(E+i\eta)\,dE .
\ee
Here the last inequality resulted from translating the energy variable in
\eqref{gap} and using the first inequality in~\eqref{relativeweight} again. 
Note that $p_\lambda(b)=0$ for $|b|>2\lambda$, so the preceding comparison 
applies throughout the integral. Rescaling~\eqref{eq:comp0} we hence arrive at 
\[
(\rho*\rho)\!\left(\frac a{2\lambda}\right)J_\chi(a)
\le12\|\rho\|_\infty  \int_\R\chi(E)D_\lambda(E+i\eta)\,dE .
\]

Since $\rho$ is symmetric and belongs to $L^2(\R)$, its convolution
$\rho*\rho$ is continuous and
$(\rho*\rho)(0)=\|\rho\|_2^2>0$. We may hence find $d_\rho\in(0,1]$ and
$c_\rho>0$ such that $(\rho*\rho)(s)\ge c_\rho$ for all 
$|s|\le d_\rho$, which yields
\[
J_\chi(a)\le\frac{12\|\rho\|_\infty}{c_\rho} \int_\R\chi(E)D_\lambda(E+i\eta)\,dE 
\qquad \mbox{if}\; |a|\le2\lambda d_\rho .
\]
To cover all $|a|\le\lambda$, we pick $b=a/2$ in
\eqref{eq:increment-comparison}, to conclude the halving estimate $J_\chi(a)\le6J_\chi(a/2)$.
This may be iterated by choosing a nonnegative integer $N_\rho$ with
$2^{-N_\rho}\le2d_\rho$, such that
\[
\sup_{|a|\le\lambda}J_\chi(a)
\le6^{N_\rho}\frac{12\|\rho\|_\infty}{c_\rho} \int_\R\chi(E)D_\lambda(E+i\eta)\,dE ,
\]
which completes the proof.
\end{proof}

With $C_\rho$ from Lemma~\ref{lem:weightedshifts}, we subsequently fix
$\varepsilon_\rho=(4\sqrt2 C_\rho)^{-1}$ in~\eqref{relativeweight},
and choose $A_{K,\rho}$ accordingly. The preceding increment bound
then controls the remainder in~\eqref{dirichlet} as follows.
\begin{lemma}\label{lem:bdRD}
For this choice of $\chi$, all sufficiently small $\lambda>0$, and
every $\eta>0$,
\begin{equation}\label{eq:bdRD}
\left|\int\chi(E)\  R_\lambda(E+i\eta)\,dE\right|
\le\frac14\int\chi(E)\  D_\lambda(E+i\eta)\,dE
+C_{K,\rho}\lambda\left(\int\chi(E) \ D_\lambda(E+i\eta) \,dE\right)^{1/2}.
\end{equation}
\end{lemma}
\begin{proof}
We start from~\eqref{dirichlet} and use the triangle inequality to estimate
\begin{equation}\label{eq:startRD}
 \left|\int\chi R_\lambda\,dE\right|
\le \frac1{2}\int
 \int \left|(\Delta_{\lambda h/2}\chi)(E)\right| \mathbb E \left|\Delta_{\lambda h/2}  u_\lambda(E+i\eta) \right|\,dE\, \rho(h) \ dh 
\end{equation}
To estimate $ \left|\Delta_{\lambda h/2} u_\lambda\right| $, we now use the elementary inequality valid for any $ t\in\mathbb R $:
\begin{equation}\label{eq:elcosh}
|t|\le 2\sqrt{2}\left(
 \ln\cosh(t/2) + \sqrt{\ln\cosh(t/2)}\right). 
\end{equation}
The first term, together with the second inequality in~\eqref{relativeweight} and
\eqref{weightedshiftcontrol} and
$\sqrt2\varepsilon_\rho C_\rho =1/4$,  yields the first term in~\eqref{eq:bdRD}. For the second term, we use the Cauchy-Schwarz inequality to bound
\begin{align*}
&\int\int
 |\Delta_{\lambda h/2}\chi(E)| \;
 \mathbb E\sqrt{\ln\cosh(\Delta_{\lambda h/2}u_\lambda(E+i\eta)/2)}
 \,dE\, \rho(h) \ dh\\
&\le 
 \left(\int
       \int\frac{|\Delta_{\lambda h/2}\chi|^2}{\chi}\,dE\, \rho(h) \ dh\right)^{1/2} \, 
 \left(\int
       \int\chi(E)\,\mathbb E\ln\cosh
                     (\Delta_{\lambda h/2}u_\lambda(E+i\eta)/2)\,dE\, \rho(h) \ dh\right)^{1/2} .
\end{align*}
The last inequality in~\eqref{relativeweight} and~\eqref{weightedshiftcontrol} hence complete the proof. 
\end{proof}

\subsection{Step 4: proof of the vanishing of the discrepancy}\label{ss:fluctprop}

Combining Steps 2 and 3 we now show that, after probabilistic and energy-averaging over the unperturbed spectrum, the discrepancy vanishes as $\lambda, \eta \downarrow 0$. 
\begin{proposition}\label{fluctprop}
For every compact interval $K\subset(-2\sqrt2,2\sqrt2)$ there is some $ C_K \in (0,\infty) $ such that for all sufficiently small $\lambda>0$ and $0<\eta\le1$:
\begin{equation}\label{fluctuation}
0\le\int_K D_\lambda(E+i\eta)\,dE\le C_K(\lambda^2+\eta) .
\end{equation}  
\end{proposition}
\begin{proof}
    We integrate the identity $ D_\lambda = 2L_\lambda - R_\lambda $ with the function $ \chi $ from~\eqref{weight}. Thanks to Proposition~\ref{prop:L}, the respective integral over the term containing $ f^2 $ and $ L_\lambda $ is bounded according to
    \begin{equation}
\left|\int f(E)^2L_\lambda(E+i\eta)\,dE\right|
\le C_K(\lambda^2+\eta).
    \end{equation}
    To control the tail, the Cauchy--Riemann equations for the 
logarithm give
$\partial_\eta L_\lambda(E+i\eta) =\partial_E\mathbb E\arg\hGamma_\lambda(E+i\eta)$.
Integration by parts and $0<\arg\hGamma_\lambda<\pi$ imply
\begin{equation}\label{phase}
\left|\partial_\eta\int e^{-\sqrt{1+E^2}}
             L_\lambda(E+i\eta)\,dE\right|
\le\pi\int\left|\frac d{dE}e^{-\sqrt{1+E^2}}\right|\,dE .
\end{equation}
At $ \eta = 1 $, the apriori bound~\eqref{eq:apriori} guarantees
$|L_\lambda(E+i)|\le C+\ln(E^2+3)$ at some $ C $ uniformly in $\lambda$.
Integrating \eqref{phase} between $\eta$ and $ 1 $ therefore shows
$
\left|\int e^{-\sqrt{1+E^2}}L_\lambda(E+i\eta)\,dE\right|\le C $. 
Multiplying by the coefficient $A_{K,\rho}\lambda^2$, we hence arrive at 
\begin{equation}\label{weightedsource}
\left|\int\chi(E)L_\lambda(E+i\eta)\,dE\right|
\le C (\lambda^2+\eta)
\end{equation}
with some enlarged constant $ C $. We conclude from the above and Lemma~\ref{lem:bdRD}
\begin{align*}
& \int\chi(E) D_\lambda(E+i\eta) \,dE  
\le C (\lambda^2+\eta) + \left|\int\chi(E) R_\lambda(E+i\eta)\,dE\right| \\
& \quad \leq C (\lambda^2+\eta) + \frac{1}{4} \int\chi(E) D_\lambda(E+i\eta)\,dE 
+ C_K \lambda\left(\int\chi(E)  D_\lambda(E+i\eta)\,dE\right)^{1/2}.
\end{align*}
Young's inequality bounds the last term by
$\frac14\int\chi(E) D_\lambda(E+i\eta)\,dE+C\lambda^2$.
Absorbing it and using $\chi\ge1$ on $K$, we arrive at the claim. 
\end{proof}

\subsection{Step 5: from the vanishing of discrepancy to the lack of fluctuations}\label{ss:modulusRe}

The vanishing of the discrepancy $ D_\lambda $ implies the following displacement continuity of $u_\lambda$ and $\mathcal L_\lambda$ under energy shifts.
\begin{lemma}\label{lem:translation}
Let $K\subset(-2\sqrt2,2\sqrt2)$ be a compact interval. There are
$\varepsilon_K,\lambda_K>0$ and $C_{K,\rho}<\infty$ such that
for $0<\lambda\le\min\{\lambda_K,\varepsilon_K\}$,
$0<\eta\le\lambda^2$, and $|a|\le\varepsilon_K$,
\begin{equation}\label{ltranslation}
\begin{split}
\mathbb E\int_K
 |u_\lambda(E+a+i\eta)-u_\lambda(E+i\eta)|\,dE
 &\le C_{K,\rho}(\lambda+|a|),\\
\mathbb E\int_K
 |\mathcal L_\lambda(E+a+i\eta)-\mathcal L_\lambda(E+i\eta)|\,dE
 &\le C_{K,\rho}(\lambda+|a|).
\end{split}
\end{equation}
\end{lemma}
\begin{proof}
We choose $\varepsilon_K>0$ so that
$K_* \coloneqq K+[-4\varepsilon_K,4\varepsilon_K]$
is compactly contained in $(-2\sqrt2,2\sqrt2)$.
We now use the weight \eqref{weight} with $f=1$ on $K_*$.
The proof of Proposition~\ref{fluctprop} gives, before its final
restriction to a compact interval,
\[
\int\chi(E) D_\lambda(E+i\eta) dE \le C_{K,\rho}(\lambda^2+\eta).
\]
By Lemma~\ref{lem:weightedshifts} and $\chi\ge1$ on $K_*$, for
$|b|\le\lambda$, we have
\[
\mathbb E\int_{K_*}
\ln \cosh \Bigl(\frac{u_\lambda(E+b+i\eta)-u_\lambda(E+i\eta)}{2}\Bigr)\,dE
\le C_{K,\rho}(\lambda^2+\eta).
\]
Combining \eqref{eq:elcosh} with Cauchy--Schwarz therefore yields the bound
\begin{equation}\label{averagedgeneral}
\sup_{|b|\le\lambda}\mathbb E\int_{K_*}
 |u_\lambda(E+b+i\eta)-u_\lambda(E+i\eta)|\,dE
\le C_{K,\rho}
 \bigl(\lambda^2+\eta+\sqrt{\lambda^2+\eta}\bigr).
\end{equation}
For $\eta\le\lambda^2$ and sufficiently small $\lambda$, this is
at most $C_{K,\rho}\lambda$. For arbitrary $|a|\le\varepsilon_K$, we now 
split the translation by $a$ into at most $1+|a|/\lambda$ equal increments of size
at most $\lambda$. Every intermediate interval lies in $K_*$,
so the triangle inequality proves the first bound in
\eqref{ltranslation}. The same argument applies uniformly if $K$
is replaced by any translate $K+b$ with $|b|\le\varepsilon_K$.

For the second bound, we start from the identity 
$2\mathcal L_\lambda=\mathcal D_\lambda+\mathcal R_\lambda$.
Non-negativity and Proposition~\ref{fluctprop} imply
\[
\mathbb E\int_K
 |\mathcal D_\lambda(E+a+i\eta)-\mathcal D_\lambda(E+i\eta)|\,dE
\le C_{K,\rho}(\lambda^2+\eta).
\]
By \eqref{def:R}, the increment of $\mathcal R_\lambda$ is a sum
of three increments of $u_\lambda$, with coefficients
$1/2,1/2,-1$. For the two forward terms, we condition on $h_1$, and 
use independence of $h_1$ and $S\mathbf h$, and shift the interval
by $\pm\lambda h_1$. These shifts have size at most
$\lambda\le\varepsilon_K$. The first bound, including its
uniformity for these translated intervals, applies. This proves
the second bound in \eqref{ltranslation}.
\end{proof}

This yields the crucial input for the proof of the main result, Theorem~\ref{thm:distfree}:
\begin{proposition}\label{prop:modconv}
    For every compact interval $K\subset(-2\sqrt2,2\sqrt2)$:
    \begin{equation}\label{eq:modconv}
        \lim_{\lambda \to 0} \limsup_{\eta \downarrow 0}\  \mathbb{E}\int_K \left| \Re \mathcal{F}_\lambda(E+i\eta) \right| dE = 0 . 
    \end{equation}
\end{proposition}
\begin{proof}
    We choose a nonnegative mollifier $0\leq \phi_\varepsilon \in C_c^\infty(-\varepsilon,\varepsilon) $ with integral one and $\varepsilon>0$ small enough that all test translates for $E\in K$ stay in
$ (-2\sqrt{2},2\sqrt{2}) $. By Proposition~\ref{prop:L} and the fact that the constant ($C_{\phi_\epsilon}$) can be taken uniform over the collection of translates $ \phi_\varepsilon(E- \cdot) $ with $ E \in K $, the convolution $ (\phi_\varepsilon * \mathcal{L}_\lambda)(E+i\eta,\mathbf{h}) :=  \int \phi_\varepsilon(a) \mathcal L_\lambda(E-a +i\eta,\mathbf{h}) \ da $ satisfies
\[
 \sup_{E\in K}\sup_{\mathbf{h} } \left|(\phi_\varepsilon*\mathcal{L}_\lambda)(E+i\eta,\mathbf{h}) \right|
\le C_{K,\varepsilon}(\lambda^2+\eta)
\]
with some $ C_{K,\varepsilon} < \infty$.
On the other hand, Lemma~\ref{lem:translation} implies that for any $ 0 < \eta \leq \lambda^2 $ with $ \lambda > 0$ small enough:
\[
\begin{aligned}
&\mathbb E\int_K
 |\mathcal L_\lambda(E+i\eta)
       -(\phi_\varepsilon *\mathcal L_\lambda)(E+i\eta)|\,dE\\
&\quad\le\int\phi_\varepsilon(a)\,
 \mathbb E\int_K|\mathcal L_\lambda(E+i\eta)
                    -\mathcal L_\lambda(E-a+i\eta)|\,dE\,da \le C_K(\lambda+\varepsilon).
\end{aligned}
\]
Since $ \lim_{\eta \downarrow 0} \int_K | \mathcal{L}_0(E+i\eta) | \ dE = 0 $, and since for fixed $\lambda>0$ all sufficiently small $\eta$ satisfy $\eta\le\lambda^2$, the above bounds yield
\[
\limsup_{\eta\downarrow0}\, \mathbb E\int_K |\Re\mathcal F_\lambda(E+i\eta)|\,dE \, \le \, C_K(\lambda+\varepsilon) + C_{K,\varepsilon}\,\lambda^2\, |K| \, .
\]
The claim~\eqref{eq:modconv} follows by letting $\lambda\to0$, since $ \varepsilon > 0 $ can be taken arbitrarily small.
This concludes the proof. 
\end{proof}

\subsection{Step 6: proof of Theorem~\ref{thm:distfree}}\label{ss:proofdistfree}

\begin{proof}[Proof of Theorem~\ref{thm:distfree}] 
1.~Proposition~\ref{prop:modconv} establishes the $ L^1 $-convergence of $ \Re \mathcal{F}_\lambda $. 
Since $ z \mapsto \mathcal{F}_\lambda(z ,\mathbf{h}) $ is an analytic function on $ \C^+ $, whose imaginary part is bounded $ | \Im \mathcal F_\lambda(z) | \leq \pi $, we conclude:
\begin{align}\label{eq:Imest}
    & \frac{1}{2} \mathbb{E}\int_K |\Im \mathcal{F}_\lambda(E+i\eta) |^2 dE \leq \mathbb{E}\int_K \left( \cosh(\Im \mathcal{F}_\lambda(E+i\eta) ) -1\right) \ dE \notag \\
    & \leq \left| \Re \mathbb{E}\int_K \left( \cos(\mathcal{F}_\lambda(E+i\eta) ) -1 \right) dE \right| + \cosh(\pi) \; \mathbb{E}\int_K  |\Re \mathcal{F}_\lambda(E+i\eta) |dE .
\end{align}
Here the first is the elementary estimate $ x^2/2  \leq \cosh(x) -1 $. The second inequality uses the identity $ \cosh(y)-1
=\Re [\cos (x+iy) -1]
+[1-\cos(x)]\cosh(y)$ for any $ x, y \in \mathbb{R} $ as well as the elementary estimate $ 1- \cos(x)\leq |x| $. 
The last term on the right side of~\eqref{eq:Imest} goes to zero in the limit of Proposition~\ref{prop:modconv} (first $\limsup_{\eta\downarrow0}$, then $\lambda\to0$). 
The first term on the right-hand side also converges to zero. This follows by deforming the integral along $K$ into the upper half-plane, to a contour at height $t_0>0$ over $K$ joined to the endpoints of $K$ by vertical segments.  Since $ \left| \cos \mathcal F_\lambda(z)\right| \leq \cosh(\pi)  $, the vertical segments contribute at most $2t_0(1+\cosh\pi)$, while along the horizontal part $\lim_{\eta\downarrow 0} \mathcal{F}_\lambda(E+i(\eta+t_0) ) = \mathcal{F}_\lambda(E+it_0 )  \to 0$ as $\lambda\to0$, by the bound~\eqref{loggrowth}.  Letting finally $t_0\to0$ completes the proof of~\eqref{eq:L1F}.\\[.5ex]
\noindent
2.~Since $ \hGamma_\lambda - \hGamma_0 =\left( \exp\left( \mathcal{F}_\lambda \right) - 1 \right)  \hGamma_0  $, 
the $ L^1 $-convergence~\eqref{eq:L1F}, the continuity of $ \eta \mapsto \hGamma_0(E +i\eta) $, the almost sure convergence of $\hGamma_\lambda(E+i\eta)$ to $\hGamma_\lambda(E+i0)$ at Lebesgue-almost every $E$, and Fatou's lemma imply that for any $ \varepsilon>0 $:\begin{equation}\label{conclusion}
\lim_{\lambda\downarrow0} 
\int_K\mathbb P\!\left(
|\hGamma_\lambda(E+i0)-\hGamma_0(E+i0)|>\varepsilon
\right)\,dE=0 . 
\end{equation}
The convergence of the ac-densities hence follows from the above distributional convergence as in~\cite[Prop. B2]{ASW06}. 
\end{proof}

\begin{proof}[Proof of Theorem~\ref{thm_4}]
By \eqref{ACpositivity}, for every sufficiently small $\lambda>0$, the root's spectral measure of $\widehat H(\lambda,\h)$ has an ac component of positive mass with positive probability. The operator's ac spectrum is therefore nonempty with positive probability. The global dichotomy in Theorem~\ref{thm_2} implies that it is almost surely all of $\R$. The scalar shift by $\lambda U_0$ preserves this conclusion.
\end{proof}

\section{Discussion}

The model discussed here fits somewhere between that of a single particle on a graph and a many-particle system: the kinetic part of its Hamiltonian resembles the former, and its random potential the latter.  Following are some of the questions which remain open.

\begin{enumerate} 
\item {\it The phase diagram.}  By Theorem~\ref{thm_2}, at each $\lambda>0$ the absolutely continuous spectrum is almost surely either all of $\R$ or empty.  For strong disorder it is proven here that the localization is complete, whereas for weak disorder it is only proven that the absolutely continuous spectrum covers all of $\R$, which does not yet preclude other spectral components.  This leaves the following questions:
\begin{enumerate}[label=(\alph*)]
\item In the ac-full regime, is the spectrum purely absolutely continuous, or could there be other spectral components embedded in it? The applicability of a purity criterion as in the single-particle case~\cite{JL20,JL26} is not obvious.
\item In the ac-null regime, is the spectrum always pure point, or is there yet another phase, i.e.\ a range of values of $\lambda$ in between, in which the spectrum is singular continuous?
\end{enumerate}

\item {\it Transport in the delocalized regime.}  For a single particle on the Bethe lattice at weak disorder the spreading of wave packets is ballistic~\cite{K2}.  What is the nature of transport in the present model's ac-full regime, where the relevant energies keep spreading along the stack?

\end{enumerate}

\appendix 

\section{Spectral recursion relation and a Null-Conull dichotomy} \label{App_dichotomy}

Following is the proof of the general statement on which  the derivation of Theorem~\ref{thm_2} has been based.

\begin{proposition}[restatement of Prop. \ref{prop_recursion}] 
Let $(\Omega,\mathcal F,\mathbb P)$ be a probability space on which $S$ is a measure preserving
 ergodic mapping, and  
\be
    \omega\longmapsto W_\omega\subset\R
\ee
a random measurable subset of $\R$, to be understood as defined mod $0$ (i.e. modulo Lebesgue-null sets).  
Assume that
\begin{equation} 
   W_\omega =    \bigl(W_{S\omega}+h\bigr)   \cup   \bigl(W_{S\omega}-h\bigr) \qquad  \mbox{$\pmod 0$} 
   \label{sshift_A} 
\end{equation}
where $h = h(\omega)$ is a random variable which is independent of  $W_{S\omega}$, of a symmetric and absolutely continuous distribution $\rho$
 with $\E_\rho (|h|)<\infty$. Then 
\be
  \begin{aligned}
      \mbox{either} \qquad & W_\omega=\mathbb R\pmod 0  \quad \mbox{almost surely}\\
      \mbox{or}\qquad  & |W_\omega|=0 \quad \mbox{almost surely},
  \end{aligned}  
\ee
where $|W|$ denotes the set's Lebesgue measure.
\end{proposition}

\begin{proof}   The proof is in three steps.  Each is related to the key relation \eqref{sshift_A} and measure preserving property of $S$, plus one of the added assumptions.
\begin{enumerate} 
\item Extraction from  \eqref{sshift_A} of superharmonicity under a recurrent random walk, and its implication under the moment condition (here the absolute continuity of $\rho$ is used for the continuity of $Kg$)
\item Proof of the pointwise null--conull dichotomy, for which a role is played by the absolute continuity of $\rho$
\item A zero-one law for the null alternative, enabled by ergodicity.  

\end{enumerate}

\noindent (1)  Consider  the `expected occupation' measure, which assigns to each $A\subset \R$
\begin{equation}
   \mu(A):=\mathbb E\,|W_\omega\cap A|\, .
   \label{eq:occupation-measure}
\end{equation}
The measure is clearly absolutely continuous with respect to Lebesgue
measure, and of the form
\be
   \mu(dx)\, =\, g(x)\,dx
\ee
for some measurable function $0\leq g\leq1$.

Since by \eqref{sshift_A} the set $W_\omega$ contains $W_{S\omega}+h$ (mod $0$), the independence of $h$ from $W_{S\omega}$ and the measure preserving property of $S$ yield
\begin{equation}
   \mu(A) \, \geq \,  \mathbb E\left(|(W_{S \omega} +h) \cap A| \right)
   \, = \,  \int_\R  \mu(A-h)\, \rho(dh) \, = \,  \int_\R  \mu(A+h)\, \rho(dh)\, ,
   \label{pre_sup}
\end{equation}
where the last equality is by the symmetry of $\rho$.
Passing to densities that gives
\begin{equation}
   g(x)
   \geq
    \int g(x+h)\, \rho(dh)
   \qquad\text{for Lebesgue-almost every }\, x \in \R .
   \label{eq:rho-superharmonic}
\end{equation}

Abbreviating
\be
   (Kf)(x)   \coloneqq \int_{\R}   f(x+h) \, \rho(dh)
\ee
the inequality \eqref{eq:rho-superharmonic} reads
\be
   g \geq K g\,.
\ee

Since $K$ is positivity preserving and integrates against an absolutely continuous measure, the almost-everywhere inequality $g\geq Kg$ implies that a similar relation, $u\geq Ku $, holds everywhere for the function
\be
   u: =K g\,
\ee
which is bounded and continuous; the continuity follows from the representation $Kg(x) = \int g(y)\, \rho(y-x)\, dy$ with $\rho\in L^1(\R)$.   
Thus $u$ is a bounded superharmonic function for the
random walk on $\R$ whose increments have the distribution $\rho(h) dh$.  
Under its assumed symmetry and finite moment conditions, the walk is recurrent.
Such random walks have the ``Liouville property'': every bounded, continuous superharmonic function is constant (cf.~\cite{R}); in particular
\be
   K g\equiv c
\ee
for some $c\in[0,1]$.  

Since $g\geq Kg = c$ almost everywhere, the function $g-c$ is non-negative almost everywhere, while $K(g-c) = Kg - c \equiv 0$.  By Fubini, for every bounded interval $A$:
\be
0 \, = \, \int_A K(g-c)(x)\, dx \, = \, \int_\R \rho(dh) \int_{A+h} \big(g(y)-c\big)\, dy \, .
\ee
Applying this to $A = [-n,n]$, $n\in \N$, and using $g-c\geq 0$, one finds that for $\rho$-almost every $h$, the function $g-c$ vanishes almost everywhere on $[-n,n]+h$ for all $n$.
This implies that
\begin{equation}
   g(x) = c   \qquad\text{for Lebesgue almost every}\, x \in \R .
   \label{eq:rho-constant}
\end{equation}

\noindent (2) We now use the union structure appearing in the recurrence relation~\eqref{sshift_A}.  For every bounded Borel set $A$,
\eqref{eq:rho-constant} gives
\be
   \mathbb E\,|(W_{S\omega}+h)\cap A|
   =
   c|A|,
\ee
and, by symmetry of the distribution of $h$,
\be
   \mathbb E\,|(W_{S\omega}-h)\cap A|
   =
   c|A|.
\ee
On the other hand, by \eqref{sshift_A},
\be
   \mathbb E\left|
      \bigl[(W_{S\omega}+h)\cup(W_{S\omega}-h)\bigr]\cap A
   \right|
   =
   c|A|.
\ee
Therefore
\be
   \mathbb E\left|
      \bigl[(W_{S\omega}-h)\setminus(W_{S\omega}+h)\bigr]\cap A
   \right|  + \mathbb E\left|
      \bigl[(W_{S\omega}+h)\setminus(W_{S\omega}-h)\bigr]\cap A
   \right| 
   =0.
\ee
Taking a countable exhaustion of $\mathbb R$ by bounded intervals, we
obtain  $ W_{S\omega}+h  = W_{S\omega}-h   \pmod0 $ almost surely, or,
equivalently,
\begin{equation}
   W_{S\omega} = W_{S\omega}+2h \pmod0
   \qquad\text{for $ \mathbb{P} $-almost all $\omega $ and $\rho$-almost all $ h $.}
   \label{eq:translation-invariance}
\end{equation}

It follows that for almost every realization of $W$,
\begin{equation}
      W=W+t\pmod0
   \qquad\text{for almost every $t$ with respect to the distribution of $2h$}.
   \label{eq:ae-translations}
\end{equation}
For such a $W$, let
\be
   G_W  := \{t\in\mathbb R:W+t=W\pmod0\}.
\ee
This set forms a closed additive subgroup of $\mathbb R$ (by continuity of translations in $L^1_{\rm loc}(\R)$), and, 
since the distribution of $2h$ is absolutely continuous,
\eqref{eq:ae-translations} implies that $G_W$ has positive Lebesgue
measure.  By Steinhaus' theorem, $G_W-G_W=G_W$ contains a neighborhood
of the origin.  Since  $G_W$  is closed under addition, this implies that $G_W=\mathbb R$.

Thus $W$ is invariant modulo null sets under every translation.  Its
indicator function is therefore translation invariant in $L^1_{\rm
loc}(\mathbb R)$, and consequently is constant almost everywhere.
It readily follows that $W$ is either null or co-null.

\noindent (3) Since translations preserve Lebesgue-null sets, and 
the union of two translates of the same set is null if and only if that
set itself is null, the assumption \eqref{sshift_A} implies
\be
  |W_\omega|=0 \quad\Longleftrightarrow\quad
   |W_{S\omega}|=0 \qquad\text{almost surely}.
\ee
Hence the event
\be
   \mathcal N:=\{\omega \in \Omega :|W_\omega|=0\}
\ee
is $S$-invariant modulo null sets.  Combined with the ergodicity of $S$ this implies 
\be
   \mathbb P(\mathcal N)\in\{0,1\}\,.
\ee
Combined with step (2), according to which almost surely $W_\omega$ is either null or conull, this yields the claim: if $\mathbb P(\mathcal N)=1$ the set $W_\omega$ is almost surely null, and if $\mathbb P(\mathcal N)=0$ it is almost surely conull, i.e. $W_\omega = \R \pmod 0$.
\end{proof}

\section{An eigenfunction correlator bound} \label{App_ECbound} 
We prove the finite-volume estimate stated in Proposition~\ref{prop:EFC}, which is restated for the reader's convenience. 

\begin{proposition}[restatement of Proposition~\ref{prop:EFC}]
Let $H=T+V$ be a self-adjoint operator on $\ell^2(\G)$,  with $V$ a random potential on a finite graph $\G$.
If for some  $ B \subsetneq \G $ and a pair of sites  $x\in B$, $y\in \G\setminus B$,  
the conditional expectation of the spectral measure $ \mu_y(I) $ associated with $ H $ 
and  the unit vector $ \delta_y \in \ell^2(\G)$ is uniformly bounded, i.e. almost surely,
\begin{equation}\label{localsa_app}
 \E\big[\mu_y(J)\mid\mathcal A_B\big]\leq C|J|
 \quad\hbox{for every Borel set }J\subset I.
\end{equation}
Then, for any bounded, open interval $I\subset\R$, any $0<s<1$ and $0<\bt\leq s/(1+s)$,
\begin{equation}\label{eq:prop_app}
 \E Q(y,x,I,\bt)\leq C^{\bt/s}
 \sum_{\substack{x'\in B\\y'\notin B}}|\langle x'|T|y'\rangle|^{\bt}
 \liminf_{\eps\downarrow0}
 \left(\int_I\E\big|\langle x|(H_B-E-i\eps)^{-1}|x'\rangle\big|^s\,dE\right)^{\bt/s}.
\end{equation}
\end{proposition}

\begin{proof}
Let $P_B$ be the projection onto $\ell^2(B)$ and let $P_\alpha$ be an eigenprojection of $H$. The eigenvalue equation implies, for $\eps>0$,
\begin{equation}\label{eq:key}
 P_BP_\alpha=-(H_B-E_\alpha-i\eps)^{-1}
 \big(P_BT P_{\G\setminus B}+i\eps P_B\big)P_\alpha.
\end{equation}
Abbreviating $G_B(x,x';z):=\langle x|(H_B-z)^{-1}|x'\rangle$, we insert~\eqref{eq:key} into~\eqref{eq:Qdef} and use $|a+b|^{\bt}\leq|a|^{\bt}+|b|^{\bt}$.
In each eigenvalue sum, we apply H\"older's inequality with $p=s/\bt$ and $q=s/(s-\bt)$. Since $1-\bt=p^{-1}+(1-\bt q)q^{-1}$, the two factors are $\big(\int_I|G_B(x,x';E+i\eps)|^s\,\mu_y(dE)\big)^{1/p}$ and $Q(y,y',I,\bt q)^{1/q}$, respectively. The latter is at most one because $\bt q\leq1$. The same argument applies to the $i\eps P_B$ term, with $y'=x'$. Consequently,
\begin{align}\label{eq:expanded}
 Q(y,x,I,\bt)\leq & \ 
 \sum_{\substack{x'\in B\\y'\notin B}}|\langle x'|T|y'\rangle|^{\bt} \Big( \int_I|G_B(x,x';E+i\eps)|^s\,\mu_y(dE)\Big)^{\bt/s} \notag \\
 & \qquad +\eps^{\bt}\sum_{x'\in B}\Big( \int_I|G_B(x,x';E+i\eps)|^s\,\mu_y(dE)\Big)^{\bt/s}.
\end{align}
The function $|G_B(x,x';E+i\eps)|^s$ is $\mathcal A_B$-measurable and nonnegative. Conditional measure domination~\eqref{localsa_app} and Tonelli's theorem therefore yield
\[
 \E\int_I|G_B(x,x';E+i\eps)|^s\,\mu_y(dE) \leq C \int_I\E|G_B(x,x';E+i\eps)|^s\,dE.
\]
Taking expectations in~\eqref{eq:expanded} and using Jensen's inequality, we then arrive at
\begin{align}\label{eq:summary}
 \E Q(y,x,I,\bt)\leq C^{\bt/s}
 \left[\sum_{\substack{x'\in B\\y'\notin B}}|\langle x'|T|y'\rangle|^{\bt}\Big( \int_I\E|G_B(x,x';E+i\eps)|^s\,dE\Big)^{\bt/s}\right. &  \notag \\
  \left. \quad +\eps^{\bt}\sum_{x'\in B}\Big( \int_I\E|G_B(x,x';E+i\eps)|^s\,dE\Big)^{\bt/s}\right]  & .
\end{align}
Since the left side does not depend on $\eps$, the claim follows by taking $\liminf_{\eps\downarrow0}$.  The $\eps^{\bt}$-term vanishes in this limit, since the energy-integrated fractional moment stays bounded (see \cite{AiWa_book} for details).   
\end{proof}

\section{A priori bounds on the root's Green function} \label{App_apriori}

In this short appendix, we collect some simple a priori bounds on the Green function $  \hGamma_\lambda(z,\mathbf{h}) := \Gamma_\lambda(\ssigma_0, z, \mathbf{h},0) $ introduced in~\eqref{eq:hGamma} and analyzed in Section~\ref{sec:Im}.

\begin{proposition}\label{perturbation}
For $z=E+i\eta\in\C^+$, $\lambda\in\R$, and $\h\in[-1,1]^{\N}$,
\begin{equation}\label{B2}
 |\hGamma_\lambda(z,\h)-\hGamma_0(z)|
 \le\frac{\lambda^2}{\eta^3}.
\end{equation}
\end{proposition}
\begin{proof}
To justify the resolvent expansion with the unbounded potential, first set
$U^{(M)}(\ssigma):=U(\ssigma)\1[|\ssigma|\le M]$, with $U_0=0$.
This is a bounded multiplication operator. Abbreviating
$R_0=(T-z)^{-1}$ and $R_{\lambda,M}=(T+\lambda U^{(M)}-z)^{-1}$.
A twofold application of the resolvent identity yields
\begin{equation*}
 \bra{\ssigma_0}(R_{\lambda,M}-R_0)\ket{\ssigma_0}
 =-\lambda\bra{\ssigma_0}R_0U^{(M)}R_0\ket{\ssigma_0}+\lambda^2\bra{\ssigma_0}R_0U^{(M)}R_{\lambda,M}U^{(M)}R_0\ket{\ssigma_0}.
\end{equation*}
The free factorization gives
$R_0(\ssigma_0,\ssigma)=(-1)^{|\ssigma|}\hGamma_0^{|\ssigma|+1}$.
Since $\sum_{|\ssigma|=n}U(\ssigma)=0$, the first-order term vanishes.
Moreover,
\[
 \sum_{|\ssigma|=n}U(\ssigma)^2
 =2^n\sum_{j\le n}h_j^2\le n2^n.
\]
Since $2|\hGamma_0|^2<1$, we obtain, uniformly in $M$,
\[
 \|U^{(M)}R_0\delta_{\ssigma_0}\|^2
 \le |\hGamma_0|^2\sum_{n\ge1}n\big(2|\hGamma_0|^2\big)^n
 =\frac{2|\hGamma_0|^4}{(1-2|\hGamma_0|^2)^2}.
\]
Taking imaginary parts in \eqref{recursion_0}, we conclude
\[
 1-2|\hGamma_0|^2=\frac{\eta|\hGamma_0|^2}{\Im\hGamma_0}
 \ge\eta|\hGamma_0|.
\]
Thus, the last norm squared is at most $\eta^{-2}$.
The same bound holds with $z$ replaced by $\bar z$, so by the Cauchy--Schwarz inequality and the norm bound
$\|R_{\lambda,M}\|\le\eta^{-1}$ the second-order term is bounded from above by
$\lambda^2\eta^{-3}$.
Finally, the sequence of operators $T+\lambda U^{(M)}$ converges to $\widehat H$ on the common core of finitely supported vectors, hence in the strong-resolvent sense. Taking $M\to\infty$ proves \eqref{B2}.
\end{proof}

In Section~\ref{sec:Im} we also use the following elementary bounds, valid for all
$\lambda$ and $\h$ at $z = E+i\eta \in \C^+$:
\begin{equation}\label{eq:apriori}
  \eta^{-1} \,\ge\, |\hGamma_\lambda(z,\h)| \,\ge\, \Im\hGamma_\lambda(z,\h)
  \,\ge\, \frac{\eta}{E^2+\eta^2+2} \, .
\end{equation}
The last inequality follows by Jensen's inequality from
$\Im\hGamma_\lambda(z,\h) = \eta\int \frac{\mu_{\ssigma_0}(dx)}{(x-E)^2+\eta^2}$
and the moments $\int x\,\mu_{\ssigma_0}(dx) = \bra{\ssigma_0}\widehat H(\lambda,\h)\ket{\ssigma_0} = 0$,
$\int x^2\,\mu_{\ssigma_0}(dx) = \bra{\ssigma_0}\widehat H(\lambda,\h)^2\ket{\ssigma_0} = 2$
of the spectral measure $\mu_{\ssigma_0}$ at the root.

\section*{Acknowledgments}  The work of MA was supported in part by a Simons Foundation grant.    
SW acknowledges support of the Deutsche Forschungsgemeinschaft (DFG, German Research Foundation) under Germany's Excellence Strategy--EXC--2111--390814868. \\

The authors acknowledge the use of AI-tools to explore proof strategies, and for assistance in proofreading. Content and concepts of the paper are entirely the responsibility of the authors.

\end{document}